\documentclass[preprint,12pt,authoryear]{elsarticle}

\usepackage[utf8]{inputenc}
\usepackage{amssymb}
\usepackage{amsmath}
\usepackage{url}
\usepackage{multirow}
\usepackage{array}
\usepackage{algorithm}
\usepackage{algpseudocode}
\usepackage{pgfplots}
\pgfplotsset{compat=1.18}
\usetikzlibrary{pgfplots.statistics,backgrounds,fit,positioning,arrows.meta,decorations.pathreplacing}

\usepackage{microtype}
\AddToHook{env/figure/begin}{\def\baselinestretch{1}}
\AddToHook{env/table/begin}{\def\baselinestretch{1}\setlength{\abovecaptionskip}{4pt}\setlength{\belowcaptionskip}{6pt}}
\AddToHook{env/algorithm/begin}{\def\baselinestretch{1}}

\AddToHook{env/abstract/end}{\par}

\makeatletter
\def\ps@pprintTitle{%
  \let\@oddhead\@empty
  \let\@evenhead\@empty
  \let\@oddfoot\@empty
  \let\@evenfoot\@empty}
\makeatother

\begin{document}

\begin{frontmatter}

\title{Capturing and Assessing Experimentally Altered States~of~Consciousness With~Conversational~Agents in~Cognitive~Neuroscience}

\author[epfl]{Juan Carlos Farah\corref{cor1}}
\ead{juancarlos.farah@epfl.ch}
\cortext[cor1]{Corresponding authors}

\author[epfl]{Louis Albert}

\author[epfl]{Fosco Bernasconi}

\author[epfl]{Unnat Antani}

\author[epfl]{Lucas Burget}

\author[epfl]{Élise Collet}

\author[columbia]{Grace Hamilton}

\author[epfl]{Angelina Matthey-Junod}

\author[epfl]{Bruno Herbelin}

\author[epfl]{Jevita Potheegadoo}

\author[epfl,hug]{Olaf Blanke\corref{cor1}}
\ead{olaf.blanke@epfl.ch}

\affiliation[epfl]{organization={Laboratory of Cognitive Neuroscience, Neuro-X Institute, School of Life Sciences, École~Polytechnique~Fédérale~de~Lausanne~(EPFL)},
            city={Geneva},
            country={Switzerland}}

\affiliation[hug]{organization={Department of Clinical Neurosciences, University~Hospital~of~Geneva},
            city={Geneva},
            country={Switzerland}}

\affiliation[columbia]{organization={Columbia University},
            city={New York},
            state={NY},
            country={USA}}

\begin{abstract}
Large language models (LLMs) are increasingly used for psychological text analysis and as conversational agents in mental health settings.
While LLM-powered agents have recently been deployed as automated interviewers in survey, clinical, and forensic settings, their use for capturing phenomenological reports in controlled experiments remains underexplored.
We present the first application of an LLM-powered conversational agent for semi-structured phenomenological interviews in a within-subject cognitive neuroscience experiment, and propose a hierarchical Question--Interaction--Exchange--Trigger (QuIET) model combining experimenter-defined structure with LLM-generated adaptive probing for integrating such agents into experiments.
Twenty-eight healthy participants were interviewed after synchronous and asynchronous conditions of a robotic somatomotor task, the latter inducing presence hallucinations (PHs)---the sensation of a nearby presence when nobody is there.
Agent-collected Likert ratings replicated established findings, with asynchronous stimulation producing stronger PHs ($p = .017$), more passivity experiences ($p < .001$), and lower illusory self-touch ($p = .037$).
In exploratory analyses of LLM coding, two of four planned individual-level Likert--code correlations survived false-discovery-rate correction, the strongest for presence ($\rho_s = .65$, $q < .001$).
Mixed-methods transcript analyses revealed that participants used more negative language after asynchronous stimulation ($p < .001$) and, early in each interview, framed the touch as self-produced more often after synchronous stimulation.
Only 14 of 1{,}266 follow-up questions (1.1\%) introduced the timing manipulation by prohibited keyword, so the agent rarely led participants toward it.
This case study suggests that LLM-powered conversational agents can serve as valid, scalable, and reproducible tools for acquiring rich phenomenological data across experimental conditions in cognitive neuroscience.
\end{abstract}


\end{frontmatter}

\section{Introduction}
\label{sec:intro}

Subjective experience lies at the heart of cognitive neuroscience and consciousness studies, yet capturing it rigorously remains a persistent methodological challenge.
Researchers studying phenomena ranging from visual consciousness to altered states of consciousness---such as hallucinations---must rely on participants' ability to articulate experiences that are often fleeting, unfamiliar, and difficult to put into words~\citep{pienkos2019hallucinations, lau2022mnemonic}.
Despite longstanding skepticism and known limitations~\citep{nisbett1977telling}, it has recently been argued that self-reports remain the best available measurement instruments for assessing subjective thoughts and feelings, offering stronger predictive validity and greater flexibility than implicit measures, since self-reports can be adapted to almost any construct without a dedicated task~\citep{corneille2024selfreports}.
The challenge, therefore, lies not in whether to collect self-reports, but in how to do so rigorously and at scale, and here the standard tools---questionnaires and experimenter-led interviews---have well-known drawbacks.
On the one hand, questionnaires constrain responses to predefined formulations and scales, potentially missing the richness of the lived experience~\citep{varela1996neurophenomenology, petitmengin2006describing, xiao2020tell, zhang2027harnessing}.
On the other hand, interviews, while more flexible, can introduce experimenter bias, risk lacking consistency across sessions and interviewers, and are resource-intensive to conduct and analyze~\citep{demszky2023using}.
These shortcomings are even more acute for altered states of consciousness, where the transient and ineffable nature of the experience makes it especially sensitive to how, when, and by whom it is probed~\citep{olivares2015neurophenomenology, lutz2002guiding}.

The recent rise in the performance and availability of large language models (LLMs) presents a compelling opportunity to address these limitations.
LLMs can engage in natural, context-sensitive dialogue, generating adaptive follow-up questions while maintaining a consistent conversational stance across participants and sessions~\citep{demszky2023using}.
These properties have already been leveraged in adjacent domains.
Conversational agents have demonstrated clinical efficacy in mental health interventions, ranging from early rule-based systems~\citep{fitzpatrick2017delivering}, through large-scale real-world deployments of conversational artificial intelligence (AI) for triage and assessment within mental health services~\citep{habicht2024closing, rollwage2023using}, to fully generative LLM-powered chatbots and cognitive-layer architectures designed for psychotherapy interactions~\citep{heinz2025randomized, rollwage2026cognitive}.
LLM-based agents have also conducted adaptive psychiatric interviews---diagnostic interviews in which the follow-up questions are generated in response to the participant's previous answers---and have matched or exceeded the diagnostic accuracy of traditional rating scales~\citep{sikstrom2025generative}.
Beyond the clinic, conversational agents have elicited richer qualitative data than standard survey instruments~\citep{xiao2020tell, chopra2023conducting, barari2025aiassisted}.
Furthermore, LLMs have proven effective as tools for psychological text analysis, matching or exceeding dictionary-based methods for sentiment detection and thematic coding~\citep{rathje2024gpt, feuerriegel2025using}, and have recently been applied to phenomenological analysis of existing qualitative data~\citep{martinezpernia2025bridging} and to rating verbal reports of spontaneous thought in an electroencephalography (EEG) experiment~\citep{bruno2026decoding}.
Despite this rapid progress, existing deployments of LLM-powered interviewers have mostly focused on survey research~\citep{wuttke2025ai, barari2025aiassisted}, clinical assessment~\citep{sikstrom2025generative}, forensic witness interviewing~\citep{sun2025comparing}, qualitative data collection about attitudes and decision-making~\citep{cuevas2025collecting, chopra2023conducting}, and large-scale social science interviews with integrated analysis pipelines~\citep{geiecke2026conversations}.
Most recently, an LLM interviewer has been proposed for sampling inner experience in daily life~\citep{carmon2026capturing}.
Critically, to our knowledge, no prior work has deployed an LLM-powered conversational agent to conduct phenomenological interviews within a controlled cognitive neuroscience experiment, where the agent must both collect valid data and enable novel analyses of subjective experience across experimental conditions.

In this study, we bridge this gap by deploying an LLM-based conversational agent as part of a within-subject experiment in cognitive neuroscience.
As a case study, we focus on presence hallucinations (PHs)---the sensation that someone is nearby when no one is actually present~\citep{blanke2014neurological}---which are of interest in cognitive neuroscience, psychedelic research, anthropology, and medicine.
For instance, PHs are a frequent symptom of neurodegenerative diseases such as Parkinson's disease~\citep{fenelon2000hallucinations, fenelon2011feeling, bernasconi2021robotinduced, bernasconi2023theta, bernasconi2026sleep, albert2024numerosity, potheegadoo2026frontal}, occur in healthy individuals under the psychedelic substance \textit{N,N}-dimethyltryptamine (DMT)~\citep{davis2020survey, michael2021encounter}, and have been reported throughout history and across cultures~\citep{blanke2014neurological, luhrmann2021sensing}.
Research in cognitive neuroscience has shown that PHs can also be reliably induced in healthy participants through a specific somatomotor robotic procedure that manipulates the spatiotemporal congruence between self-generated movements and their corresponding somatosensory feedback signals~\citep{blanke2014neurological, bernasconi2021robotinduced, bernasconi2022}.
As this previous work has automated the \textit{induction} of PHs using a robotic system, the present work takes the next step by automating the \textit{capture and assessment} of the induced experience---so far done manually by a human experimenter, with the drawbacks noted above---using a conversational agent, completing an end-to-end pipeline from automated induction to automated capture and analysis.

Our contributions are as follows.
First, we present the design of a conversational agent built around a hierarchical Question--Interaction--Exchange--Trigger (QuIET) model that balances experimenter-defined structure with LLM-generated adaptive probing---extending recent work on probe design for chatbot interviews~\citep{jacobsen2025chatbots, wei2024leveraging} to the domain of experimental phenomenology.
Second, we test whether the agent replicates established findings by comparing the Likert ratings it elicited with the condition effects reported by prior human-administered robot-induced PH studies~\citep{blanke2014neurological, salomon2020sensorimotor, serino2021thought, bernasconi2021robotinduced, albert2024numerosity, dhanis2026pooled}.
Third, and most novel, we test individual-level convergent validity between the agent-elicited reports, coded by LLMs blind to condition, and the corresponding Likert ratings.
Finally, we examine in exploratory analyses what the text adds to the ratings, and we audit the agent's 1{,}266 follow-up questions to gauge how closely it followed its instructions.

Our study is situated at the intersection of two converging trends: (i) the use of LLMs as data collection instruments in the social sciences~\citep{demszky2023using, wuttke2025ai, chopra2023conducting} and (ii) their use as analytical tools for behavioral research~\citep{feuerriegel2025using, rathje2024gpt, martinezpernia2025bridging}.
By combining both roles within a single controlled experiment, and pairing them with the technology-based induction of a specific hallucination, we provide evidence that LLM-powered conversational agents can serve as valid, scalable, and reproducible tools for capturing subjective experience in consciousness research.

\section{Background and Related Work}
\label{sec:background}

In this section, we present related work that motivates our approach.
We begin by discussing the challenges of capturing subjective experience in cognitive neuroscience, before reviewing the literature on PHs and their robotic induction.
We then turn to the emerging role of LLMs as research tools in psychology and conclude with prior work on conversational agents for semi-structured interviews.

\subsection{Capturing Subjective Experience in Cognitive Neuroscience}

Subjective experience is a first-person phenomenon, yet scientific methods for studying it are necessarily third-person in nature.
This fundamental asymmetry has long posed a challenge for researchers in cognitive neuroscience and consciousness studies, who must infer the qualities of an experience from external reports~\citep{nisbett1977telling}.
Approaches rooted in neurophenomenology have argued for the systematic use of first-person data to guide the study of conscious states~\citep{lutz2002guiding}, and dedicated interview techniques such as micro-phenomenological interviews have been developed to elicit fine-grained descriptions of subjective experience~\citep{petitmengin2006describing}.
More commonly, however, researchers rely on self-report questionnaires (e.g., Likert scales) and experimenter-led semi-structured interviews~\citep{kvale1996interviews}.

While these methods have proven useful---characterizing the dimensional structure of hallucinations and delusions in psychiatric populations~\citep{haddock1999scales}, quantifying drug-induced phenomenology in psychedelic research~\citep{studerus2010psychometric}, and mapping the subjective structure of schizophrenia-spectrum disorders through semi-structured instruments such as the Examination of Anomalous Self-Experience~\citep{parnas2005ease}---they carry well-documented limitations.
Self-report questionnaires constrain responses to predefined categories, potentially missing the richness and nuance of the lived experience~\citep{varela1996neurophenomenology, petitmengin2006describing}.
Experimenter-led interviews allow for more flexibility, but may also introduce their own biases.
For instance, the interviewer's demeanor, phrasing, and follow-up choices can influence participant responses, leading to demand characteristics and variability across interviewers~\citep{kvale1996interviews, podsakoff2003common}.
Interviews are also particularly resource-intensive to administer and analyze, limiting their scalability.

These limitations are particularly acute when studying altered states of consciousness.
Such experiences are inherently transient, difficult to verbalize, and sensitive to the context in which they are probed~\citep{petitmengin2006describing, olivares2015neurophenomenology, lau2022mnemonic}.
This has been observed across a range of phenomena: hallucinations, whose phenomenology extends well beyond standard categorical descriptions~\citep{pienkos2019hallucinations}; meditative states, which can produce a striking variety of experiences that resist straightforward verbal report~\citep{lindahl2017varieties}; psychedelic and spiritual experiences, for which ineffability is a defining phenomenological dimension~\citep{barrett2018classic}; dream recall, which is fleeting, unstable, and quick to degrade after waking~\citep{windt2013reporting}; and flow states, which are defined by an absence of self-awareness, so that emotions can be felt without being recognized or labeled at the time~\citep{abuhamdeh2020investigating}.
A participant's memory of such an experience may also decay rapidly, and the act of describing it to an experimenter may itself reshape the recollection, especially for longer delays~\citep{nisbett1977telling, olivares2015neurophenomenology, lindahl2017varieties}.
For these reasons, there is a growing need for methods that can capture phenomenological reports in a timely, consistent, and unbiased manner.

\subsection{Presence Hallucinations and Robotic Induction}

PHs are defined as the strange sensation that somebody is nearby when no one is actually present or visible~\citep{jaspers1913allgemeine, critchley1955idea, arzy2006induction, blanke2014neurological}.
While PHs are a frequent symptom of neurodegenerative diseases such as Parkinson's disease~\citep{fenelon2000hallucinations, fenelon2011feeling}, they have also been reported by healthy individuals in different contexts~\citep{critchley1955idea, aldersonday2023varieties, barnby2023feltpresence, luhrmann2021sensing, kamp2020sensory, davis2020survey, michael2021encounter}.

Since the early 2010s, researchers have developed a somatomotor procedure that can experimentally and reliably induce PHs in both healthy participants and patients with Parkinson's disease~\citep{hara2011novel, blanke2014neurological, bernasconi2021robotinduced, bernasconi2022, rogers2021}.
In its original instantiation, participants make poking movements that are captured by a front robot while a back robot reproduces these movements on their back.
More recently, the same somatomotor manipulation has been extended to immersive virtual reality (VR)~\citep{albert2024numerosity, albert2025extrastriate}.
Introducing a temporal delay (typically 500~ms) between the front and back movements creates a spatiotemporal somatomotor conflict (the asynchronous condition) that induces a PH behind the participant.
In the synchronous condition (no delay), this sensation is absent or significantly weaker, and the stimulation instead gives rise to illusory self-touch, which is in turn absent or weaker in the asynchronous condition.
This experimental approach represented a major advance because it overcame a central challenge in studying hallucinations, addressing the unpredictable moments of appearance and the uncontrollable nature of PHs in clinical and real-world settings~\citep{blanke2014neurological, bernasconi2022}.

The experience of robot-induced PHs (riPHs) has been measured predominantly through explicit instruments, namely Likert scale questionnaires assessing the degree of PH as well as illusory self-touch, passivity experience, and loss of agency~\citep{blanke2014neurological, salomon2020sensorimotor, serino2021thought, bernasconi2021robotinduced}.
\citet{albert2024numerosity} also introduced an implicit behavioral measure based on numerosity estimations of virtual humans, providing a way to correlate PHs with changes in behavioral performance.
However, both explicit and implicit measures fall short of capturing the full phenomenological texture of the PH experience---what participants actually feel, the temporal dynamics of the sensation, and its emotional valence.
This gap motivates the present approach.
Having already automated the \textit{induction} of PHs through the robotic system, we now seek to automate the \textit{capture} of phenomenological reports through a conversational agent.

\subsection{LLMs as Research Tools in Psychology}

LLMs have demonstrated capabilities that are directly relevant to research in psychology and cognitive science.
Their ability to understand natural language, generate contextually appropriate responses, and maintain conversational coherence across extended dialogues has prompted researchers to explore their application in various aspects of the research process~\citep{demszky2023using, bail2024can}.
These applications span survey design, qualitative coding assistance, text analysis, and the simulation of human samples for pilot studies.
The use of LLMs as interviewers is reviewed in Section~\ref{sec:background-interviews}; here we focus on their use as tools for analyzing text data in the behavioral and social sciences.
\citet{feuerriegel2025using} provide a comprehensive review of natural language processing (NLP) methods for extracting psychological insights from text, contrasting dictionary-based approaches (reliable and interpretable but limited in capturing context) with LLM-based approaches (more accurate but operating as ``black boxes''), and recommend combining both to enhance robustness.
In the domain of psychological text classification, \citet{rathje2024gpt} demonstrated that GPT models accurately detect sentiment, discrete emotions, and moral foundations across 15 datasets in 12 languages and dramatically outperform English-language dictionary-based methods (\mbox{$r = .59$--$.77$} vs.\ \mbox{$r = .20$--$.30$}), with near-perfect test--retest reliability (Cohen's $\kappa = .93$--$.99$).
Beyond classification, LLMs can perform deductive thematic coding---assigning predefined codes from a codebook to text segments---with fair to substantial agreement with expert coders, particularly when codebook-centered prompts are used, though below the experts' agreement with one another~\citep{xiao2023supporting, tai2024examination}.
This is especially relevant for our work, as we are interested in analyzing the phenomenological data collected from the participants.
\citet{dunivin2025scaling} proposed a workflow for adapting qualitative codebooks for LLM comprehension and demonstrated that chain-of-thought prompting enables GPT-4 to achieve substantial to excellent agreement with human coders (Cohen's $\kappa \geq .60$ for eight of nine codes).
Evaluations of prompting strategies for qualitative coding found that the largest gain comes from moving from zero-shot to one-shot prompting, with little further gain from additional examples~\citep{xiao2023supporting}, and that no single strategy works best across constructs~\citep{liu2025qualitative}.
Across these studies, a consistent finding is that LLMs perform best in a deductive mode---when guided by clear definitions and a structured codebook---and that human oversight remains essential, particularly for interpretive or culturally nuanced tasks~\citep{ziems2024can}.
More recently, \citet{martinezpernia2025bridging} applied ChatGPT directly to phenomenological analysis of qualitative data on subjective experience, following a four-stage process from data preparation through identification of experiential structures.
Whereas a team of three human researchers required 70 hours, the LLM-assisted approach achieved comparable results in approximately 20 hours, with the model demonstrating particular strength in detecting concrete dimensions of experience such as bodily sensations and temporal dynamics.
In a cognitive neuroscience experiment, \citet{bruno2026decoding} had four LLMs rate spoken reports of spontaneous thought on 10 phenomenological dimensions.
Each report was given after 30~s of eyes-closed free thinking during EEG recording.
The LLM ratings agreed with the human-rater consensus more closely than individual human raters did, and the rated valence, alone among the 10 dimensions, could be decoded from the EEG above chance.
Because these ratings were validated against external raters, the authors left a comparison with participants' own ratings to future work, a comparison that our convergent-validity analysis makes for agent-elicited reports.
These advances in LLM-assisted qualitative analysis complement the use of LLM-based interviewers.
Together, LLM-based interviewing and analysis open the possibility of an end-to-end pipeline that both collects and analyzes phenomenological data, a direction we explore in this study.

\subsection{Conversational Agents for Semi-Structured Interviews}
\label{sec:background-interviews}

Semi-structured interviews occupy a middle ground between fully standardized questionnaires and open-ended conversations~\citep{kvale1996interviews}.
A predefined set of guiding questions ensures coverage of key topics, while the interviewer asks adaptive follow-up questions based on participant responses.
This flexibility is essential for exploring subjective experience, where unanticipated but relevant aspects of the experience may emerge during the conversation.

A growing body of work has explored virtual and automated agents as interviewers across clinical and research settings~\citep{laranjo2018conversational, provoost2017embodied}.
A seminal finding is that participants are more willing to disclose sensitive information to automated agents than to human interviewers.
For instance, \citet{lucas2014its} showed that participants in health-screening interviews who believed they were interacting with a computer-controlled virtual human reported lower fear of self-disclosure and displayed greater emotional expressivity than those who believed a human operator was present.
This effect extended beyond anonymity.
In a follow-up study with military service members, \citet{lucas2017reporting} found that participants disclosed significantly more symptoms of posttraumatic stress disorder to a virtual human interviewer than on either the official or an anonymized version of the standard assessment, suggesting that the conversational rapport provided by the agent adds value beyond the mere absence of a human observer.
\citet{philip2020trust} further demonstrated that embodied conversational agents conducting psychiatric interviews were perceived as trustworthy and well accepted by outpatients ($N = 318$), with agent credibility emerging as the primary factor distinguishing engaged from disengaged participants.
Relatedly, disclosing to a chatbot has been found to have the same emotional and relational effects as disclosing to a person~\citep{ho2018psychological}, AI-based video job interviews can increase applicants' trust~\citep{suen2023building}, and more recent work examines how users reason about and manage their disclosure decisions in everyday chatbot use~\citep{nezhad2026understanding}.

In the domain of mental health, chatbot-based interventions have demonstrated clinical efficacy, with randomized controlled trials of both rule-based and fully generative agents reporting symptom reductions relative to control conditions~\citep{fitzpatrick2017delivering, heinz2025randomized}.
The generative agent also showed a therapeutic alliance comparable to that reported for human therapists~\citep{heinz2025randomized}.
Cognitive-layer architectures have since been proposed to support LLM performance in psychotherapy interactions~\citep{rollwage2026cognitive}, and real-world deployments of conversational AI for triage and assessment within national mental health services have demonstrated improved access~\citep{habicht2024closing, rollwage2023using}.
More directly relevant for the present work, LLM-powered agents have advanced from delivering scripted content to conducting adaptive clinical interviews.
\citet{sikstrom2025generative} deployed an LLM-based agent (Alba) to conduct interviews aligned with the \emph{Diagnostic and Statistical Manual of Mental Disorders} (DSM-5) with 303 participants across nine psychiatric conditions, finding that its diagnoses agreed with participants' existing clinical diagnoses as well as or better than standard rating scales did.
\citet{weisenburger2024conversational} showed that an AI conversational assessment of depression severity correlated highly with self-report measures ($r = .73$) and was preferred by users over standardized questionnaires.
At the same time, \citet{johri2025evaluation} introduced CRAFT-MD, an evaluation framework for clinical LLM conversations across 12 medical specialties, finding that even state-of-the-art models exhibit significant gaps in conversational reasoning and history-taking---underscoring the need for careful evaluation when deploying LLM-based agents in structured interview contexts.

Conversational agents have also been shown to improve the quality of qualitative data collection.
\citet{xiao2020tell} compared an AI-powered chatbot to a standard survey platform for collecting open-ended responses ($N \approx 600$), finding that the chatbot elicited significantly more informative, relevant, and specific responses as measured by Gricean maxims~\citep{grice1975logic}.
\citet{wei2024leveraging} investigated prompt design strategies for LLM-powered chatbots collecting self-reported data, finding that chatbots covered 79\% of desired information slots during conversations, with prompt structure and persona significantly influencing data collection performance.
\citet{wuttke2025ai} directly compared LLM-conducted and human-conducted semi-structured interviews, finding that participants gave longer responses to the AI interviewer (52 vs.\ 33 words on average) while human coders rated the response quality as comparable across conditions.
\citet{zhang2027harnessing} explored AI-generated follow-up questions in semi-structured interview settings, finding that LLMs can produce relevant and contextually appropriate probes, though the dynamics of human--AI collaboration in interviews remain an active area of investigation.
At a larger scale, \citet{chopra2023conducting} conducted 381 AI-led qualitative interviews about financial decision-making, demonstrating that AI interviewers can uncover novel thematic insights---including themes that surfaced only through dynamic follow-up probing---while enabling cost-effective data collection, with responses that predicted participants' behavior six months later.
\citet{jacobsen2025chatbots} systematically compared four theory-based chatbot interview probes (descriptive, idiographic, clarifying, and explanatory) across different research stages, finding that specific probe types are more effective at different stages---a result that informed our hierarchical approach to structuring follow-up questions.
However, scaling qualitative data collection with LLMs is not without limitations.
\citet{cuevas2025collecting} found that while LLM-based chatbots elicited high-quality responses by standard communication metrics ($N = 399$), they performed poorly on a novel ``richness'' scale measuring whether responses captured the complexity and specificity of participants' social context, and inter-rater reliability between LLMs and humans remained low.
Together, these findings suggest that conversational agents can elicit responses comparable to---and in some respects richer than---those from human-led interviews, though careful attention to probe design and evaluation metrics is essential.
Closest to the present work, \citet{carmon2026capturing} developed an LLM interviewer for Descriptive Experience Sampling, a method in which participants describe the experience present at randomly timed beeps in daily life.
Co-developed with the method's originator, the interviewer appraises each reply along 11 quality dimensions before choosing its next non-leading question, and it interviews participants through an app right after each beep.
It has so far been evaluated only qualitatively, through transcript replay, expert review, and pilot testing, and has not yet been used in a controlled experiment.
The advantages of conversational agents over human interviewers are well aligned with the methodological needs outlined at the start of Section~\ref{sec:background}.
Such agents can help reduce experimenter bias, provide consistency across participants and sessions, support scalability by being available on demand through any computing device, and produce detailed logs that enable automated analysis~\citep{demszky2023using, wuttke2025ai}.
The challenge, then, lies in designing an agent that preserves the balance between experimental structure and conversational adaptability.
We address this challenge by proposing a model for configuring such agents, presented in the next section.

\section{The QuIET Model}
\label{sec:quiet-model}

As discussed in Section~\ref{sec:background-interviews}, a central challenge in using conversational agents for semi-structured interviews is to keep the experimental protocol fixed while letting the conversation adapt to each participant~\citep{jacobsen2025chatbots, wei2024leveraging}.
In this section, we present the QuIET model to address this challenge and serve as a blueprint for configuring conversational agents to administer phenomenological interviews in cognitive neuroscience experiments.
The model is built around four core abstractions---Question, Interaction, Exchange, and Trigger (whence the acronym QuIET)---and separates the fixed experimental protocol (defined by the experimenter) from the adaptive conversational behavior (generated by the LLM).
The following subsections outline the design considerations that motivate the model (Section~\ref{sec:quiet-design}), the components that make it up (Section~\ref{sec:quiet-components}), the prompt layers that drive the Interviewer (Section~\ref{sec:quiet-prompting}), and an open-source reference implementation that operationalizes it in a deployable application (Section~\ref{sec:quiet-implementation}).

\subsection{Design Considerations}
\label{sec:quiet-design}

We derive the design of the QuIET model from three requirements that emerge from the literature on semi-structured interviewing and phenomenological inquiry (Section~\ref{sec:background}).
For each requirement, we highlight the consideration drawn from the literature and the approach we propose to address it in the model.

\paragraph{Structured yet Adaptive}
\textbf{Requirement.} A semi-structured interview must cover a predefined set of topics in every session while probing each one adaptively~\citep{kvale1996interviews, petitmengin2006describing}, and recent work on chatbot interviewing frames probe design as the central methodological choice~\citep{jacobsen2025chatbots, wei2024leveraging}.
\textbf{Proposed Approach.} QuIET decouples the fixed protocol from the adaptive behavior through a hierarchy of components.
Experimenter-defined components (the Interaction, its Exchanges, and their Triggers) carry the protocol, while an LLM-generated component (the Question) carries adaptive probing within the bounds of each Exchange.

\paragraph{Phenomenologically Neutral}
\textbf{Requirement.} Phenomenological interviewing requires the interviewer to refrain from introducing the very terms the study seeks to measure, since interviewer vocabulary can shape---or even produce---the categories participants then use to describe their experience, a well-known source of demand characteristics and interviewer bias~\citep{varela1996neurophenomenology, petitmengin2006describing, lutz2002guiding, olivares2015neurophenomenology, kvale1996interviews, podsakoff2003common, nisbett1977telling}.
\textbf{Proposed Approach.} QuIET makes the constraints on agent vocabulary first-class configuration.
The study-level Experiment prompt describes the experimental setting, while the condition-level Interaction prompt specifies the terms the Interviewer must not introduce, alongside other constraints on conduct.
The Interviewer's identity and tone are factored out into a separate Interviewer prompt that can be reused across studies, and the topic-specific probing logic is factored out into a per-Exchange prompt layer.

\paragraph{Reproducible Across Sessions}
\textbf{Requirement.} Human interviewers inevitably vary in probing style, rapport, and attentiveness across participants and sessions---sources of variance that are difficult to measure and impossible to eliminate~\citep{kvale1996interviews, podsakoff2003common, demszky2023using}.
Reproducibility additionally requires that the complete record of every administered interview, including the prompts that produced it, be inspectable after the fact.
\textbf{Proposed Approach.} Every component of a QuIET-configured agent---including all prompt layers, Exchange definitions, and the transition rules between Exchanges---is part of an inspectable configuration that is identical across participants except for the optional Participant prompt.
The full conversation, together with the configuration that produced it, is recorded automatically, providing a complete and reproducible audit trail.

\subsection{Components}
\label{sec:quiet-components}

\begin{figure}[tbp]
\centering
\includegraphics[width=\textwidth]{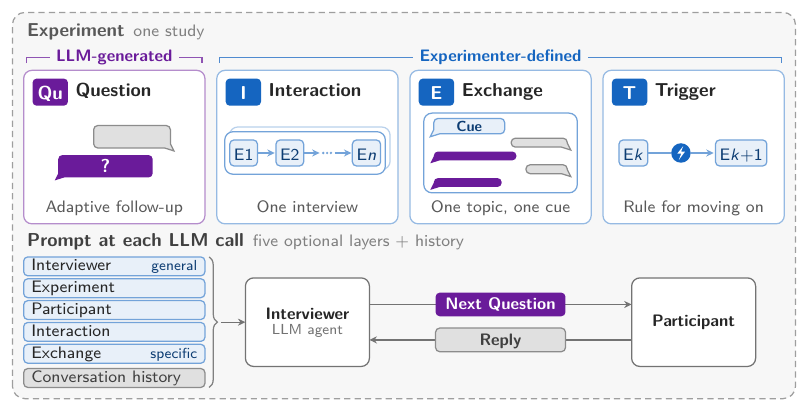}
\caption{The QuIET model. Questions (purple) are the only component the LLM generates, while Interactions, Exchanges, and Triggers (blue) are defined in advance by the experimenter, all within an Experiment that corresponds to one study. Each Interaction is an ordered sequence of Exchanges (E1 to E$n$), each organized around a fixed cue. After every turn, the Trigger of the active Exchange decides whether the conversation can move on to the next Exchange. At each call to the LLM, the configured prompt layers (Table~\ref{tab:quiet-prompts}) are prepended to the conversation history, from the most general to the most specific. Participant replies are shown in gray.}
\label{fig:quiet-model}
\end{figure}

To realize the design considerations above, the QuIET model is organized around seven components.
Four of these---Question, Interaction, Exchange, and Trigger---form the conversational core of the model and give it its name.
The remaining three---Interviewer, Participant, and Experiment---situate the conversational core within the experimental setting.
Figure~\ref{fig:quiet-model} provides an overview of how the components fit together, and Figure~\ref{fig:prompt-model} (Section~\ref{sec:case-study-agent}) shows how they were instantiated in our case study.
We describe the four core components in the order of the acronym, then the remaining three.

\paragraph{Question}
Finding the best next question to ask is the agent's core task.
A Question is a single message the LLM generates in response to the participant's replies, conditioned on the conversation so far and on whichever of the five prompt layers have been configured.
Questions are the only component the LLM produces.
Everything else in the model is defined by the experimenter ahead of time to shape that search, with Interactions and Exchanges grouping the Questions, and Triggers deciding when the conversation can move on.

\paragraph{Interaction}
Questions are grouped at two levels, and the Interaction is the outer one.
An Interaction corresponds to a single semi-structured interview, typically administered after one condition of the experimental task.
An ordered sequence of Exchanges, defined in advance by the experimenter, gives the interview its structure while leaving room for adaptive probing within each Exchange.
An Interaction is the unit at which the agent's interview-wide conduct is specified (e.g., the type of interview being performed and the vocabulary the agent must not introduce).

\paragraph{Exchange}
The Exchange is the inner level of grouping.
An Exchange is a conversational segment organized around a single opening question (the \emph{cue}), together with topic-specific instructions that guide the agent's Questions within that Exchange.
Exchanges can be of different kinds---open-ended, topic-specific, or single-response rating items---allowing a single Interaction to combine free-text elicitation with closed-response instruments such as Likert scales.
The Exchange is therefore the unit at which the experimenter decides what to probe and how.

\paragraph{Trigger}
\label{sec:quiet-transitions}
A Trigger is a per-Exchange rule that decides when the conversation can move on.
After each conversational turn, the Trigger checks the state of the Exchange, and once the Trigger has fired, the conversation can move on to the next Exchange.
What makes a Trigger fire is implementation-defined.
It can be a count of participant replies, the time elapsed, or an LLM's judgment of whether a natural-language criterion has been met.

\paragraph{Interviewer}
The Interviewer is the party that conducts the conversation.
The Interviewer's identity, conversational style, and constraints (e.g., interviewer role, tone, and limits on question length and vocabulary) are specified by an Interviewer prompt that can be reused across studies and across Participants.

\paragraph{Participant}
The Participant is the party whose subjective experience the interview is designed to investigate.
What the Interviewer knows about the Participant before the conversation begins---if anything---is specified by a Participant prompt.
Omitting the Participant prompt yields an anonymous Participant to whom the Interviewer is completely blind.
Providing a Participant prompt makes background available to the Interviewer (e.g., the Participant's relevant clinical history or prior responses), which can be useful when the protocol calls for it.

\paragraph{Experiment}
The Experiment is the outermost container, grouping together the set of Interactions administered to Participants in a given study along with the Interviewer that conducts them.
An Experiment prompt can be used to describe the broader experimental setting to the Interviewer---what the participants have just done, why, and what role the interview plays in the protocol---so that the Interviewer can frame its probing accordingly.
Tying configuration to the Experiment is what makes a QuIET deployment a self-contained, reproducible artifact.
The full specification of how the Interviewer is instructed and how the conversation is structured travels with the data the experiment produces.

\subsection{Prompts and Composition}
\label{sec:quiet-prompting}

Each QuIET-configured Interviewer is driven by up to five system-message prompt layers, each of which configures a specific component of the model and has a different scope of reuse (Table~\ref{tab:quiet-prompts}).
All five layers are optional, allowing the experimenter to choose which to include based on the demands of the study and on which contextual information is available or appropriate to expose to the Interviewer.
The layers are composed independently, so that, for example, an Interviewer prompt that has proven effective for phenomenological interviewing can be reused across studies without modification, while only the Exchange prompt varies as the conversation moves through the Interaction.

\begin{table}[htbp]
\centering
\caption{The five prompt layers of the QuIET model. Layers are listed in the fixed order in which they are prepended to the conversation history at each call to the underlying LLM. All layers are optional; omitted layers are skipped and the order of the remainder is preserved.}
\label{tab:quiet-prompts}
\small
\begin{tabular}{>{\raggedright\arraybackslash}p{0.21\textwidth}>{\raggedright\arraybackslash}p{0.23\textwidth}>{\raggedright\arraybackslash}p{0.45\textwidth}}
\hline
\textbf{Prompt layer} & \textbf{Scope of reuse} & \textbf{Role} \\
\hline
Interviewer & Across studies & Establishes the Interviewer's identity and conversational style (e.g., interviewer role, tone, constraints on question length or vocabulary). \\
Experiment & Across Interactions in an Experiment & Describes the broader experimental setting to the Interviewer (what participants have just done, why, and the role the interview plays). \\
Participant & Per Participant & Makes background about the Participant available to the Interviewer (e.g., relevant clinical history or prior responses). Omit for an anonymous Participant. \\
Interaction & Across Exchanges in an Interaction & Establishes the Interviewer's interview-wide conduct (type of interview, what the Interviewer should and should not do, vocabulary the Interviewer must not introduce). \\
Exchange & Per Exchange & Specifies the current conversational segment (the topic to explore, the cue, and how to probe within that topic). \\
\hline
\end{tabular}
\end{table}

At each call to the underlying LLM, the configured layers are prepended to the growing conversation history in the fixed order of Table~\ref{tab:quiet-prompts}, from the most general (the Interviewer prompt) to the most specific (the Exchange prompt for the active Exchange).
Because configuration that varies on a faster cadence (the Exchange prompt) is presented after configuration that varies on a slower cadence (the Interaction, Participant, Experiment, and Interviewer prompts), we expect the tendency of LLMs to use information at the end of a long context better than information in its middle~\citep{liu2024lost} to keep the Interviewer attentive to the specifics of the current Exchange while still respecting the broader constraints imposed by the higher-scope layers.

\subsection{Reference Implementation}
\label{sec:quiet-implementation}

We provide an open-source reference implementation of the QuIET model in \emph{Botticelli}, an Electron desktop application designed for configuring and deploying conversational agents in experimental settings.\footnote{\url{https://github.com/juancarlosfarah/botticelli}}
Botticelli exposes each QuIET component as a first-class configuration object.
An experimenter defines the Experiment, the Interactions and their Exchanges, the cues and Triggers for each Exchange, the Interviewer and Participants, and the prompt layers that configure them.
To make Interactions and Exchanges easy to reuse across Experiments and across Participants within an Experiment, Botticelli additionally exposes \emph{templates}---design-time definitions from which run-time instances are generated for each session.
At run time the application drives the LLM-backed conversation, renders messages through a text-based chat interface with Markdown formatting, and logs all messages with timestamps as well as participant keystroke timing.
The implementation is agnostic to the underlying LLM and the specific study domain.
Botticelli delivered the interviews in the case study below and is intended for reuse across experimental phenomenology studies.

\section{Research Questions and Hypotheses}
\label{sec:hypotheses}

Our study is guided by two main research questions.
RQ1 asks whether an LLM-powered conversational agent can collect phenomenological data that reproduce established experimental findings on riPH.
RQ2 explores what novel insights automated analysis of agent-collected text can reveal about the subjective experience under study.
Together, these questions position the conversational agent as both a replication instrument and a discovery tool for cognitive neuroscience and medicine (e.g., PH in Parkinson's disease;~\citealp{bernasconi2021robotinduced, potheegadoo2026frontal}).
We address these questions in the context of riPHs, where prior work has established ground-truth experimental findings against which the agent's output can be validated.

\begin{itemize}
    \item \textbf{RQ1 (validation):} Can a conversational agent powered by a large language model conduct semi-structured interviews that yield valid phenomenological data in a controlled cognitive neuroscience experiment about riPHs?
    \item \textbf{RQ2 (discovery):} What novel insights into the phenomenology of riPHs can be obtained through automated natural language processing analysis of agent-collected interview data?
\end{itemize}

To address RQ1, we formulate a confirmatory hypothesis based on previous results from human-conducted studies using the robotic PH induction paradigm~\citep{blanke2014neurological, salomon2020sensorimotor, serino2021thought, bernasconi2021robotinduced, albert2024numerosity, dhanis2026pooled, potheegadoo2026frontal}:

\begin{itemize}
    \item \textbf{H1 (confirmatory):} The asynchronous condition leads to significantly ($p < .05$) higher ratings on the Likert scale questions corresponding to the PH aspect (``I felt as if someone was standing close to me'') and the passivity experience aspect (``I felt as if someone else was touching my back''), and significantly lower ratings for the illusory self-touch aspect (``I felt as if I was touching my back by myself''), even when these ratings are collected by a conversational agent in the context of a semi-structured interview.
\end{itemize}

To address RQ2, we take an exploratory approach, applying sentiment analysis to test whether the valence of participants' language differs between conditions, and LLM-assisted thematic coding to identify phenomenological themes in the transcripts and relate them to the manipulation.
H1, along with a description of the methodology as well as the confirmatory and exploratory analyses, was included in the study's preregistration~\citep{farah2024assessing}.

\section{Methodology}
\label{sec:method}

We used the riPH paradigm as a case study for agent-administered phenomenological interviewing.
In a within-subject controlled behavioral experiment, participants performed the riPH robotic somatomotor task in two conditions (synchronous and asynchronous), each followed by a semi-structured interview conducted by an agent configured with the QuIET model (see Section~\ref{sec:quiet-model}).

\subsection{Case-Study Instantiation of the QuIET Model}
\label{sec:case-study-agent}

Each participant completed three Interactions: a familiarization Interaction that acquainted them with the chat interface and conversational flow, and two main Interactions---one after each condition of the robotic task (synchronous and asynchronous).
The two main Interactions, administered in counterbalanced order, followed an identical structure and prompts, ensuring consistency across conditions.

\begin{figure}[tbp]
\centering
\includegraphics[width=\textwidth]{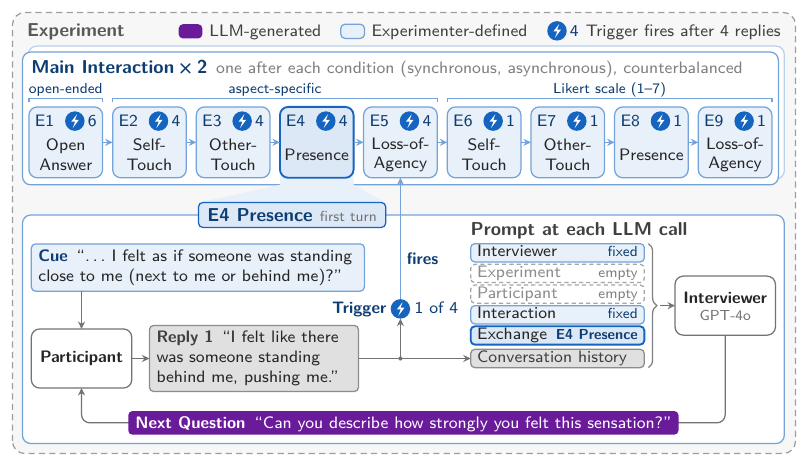}
\caption{Case-study instantiation of the QuIET model. Each participant completed a familiarization Interaction of three Exchanges (not shown) and two main Interactions with identical structure, one after each condition of the robotic task, in counterbalanced order. Each main Interaction comprised nine Exchanges in a fixed order, and each Exchange's Trigger fired after the number of participant replies shown next to its symbol. The lower panel follows the first turn of the Presence Exchange (E4), with the cue abbreviated. The participant's reply joins the conversation history and counts toward the Trigger (1 of 4). The fixed Interviewer and Interaction prompts and the E4 Exchange prompt are prepended to the history, and GPT-4o generates the next Question. The Experiment and Participant prompts were left empty, so participants were anonymous to the Interviewer. The Interviewer follows up on each reply in this way, and after the fourth reply the Trigger fires and the conversation can move on to E5.}
\label{fig:prompt-model}
\end{figure}

Each main Interaction comprised nine Exchanges presented in a fixed sequence (Figure~\ref{fig:prompt-model}): (1)~an open-ended Exchange (Open Answer) about the overall experience; (2--5)~four aspect-specific Exchanges targeting illusory self-touch, passivity experience, PH, and loss of agency; and (6--9)~four Likert scale Exchanges corresponding to the same four aspects.
The aspect-specific Exchanges were based on the questionnaire used to measure riPHs in prior studies~\citep{blanke2014neurological, salomon2020sensorimotor, serino2021thought, bernasconi2021robotinduced, albert2024numerosity, potheegadoo2026frontal}.
Topic transitions were governed by Triggers (Section~\ref{sec:quiet-transitions}) that fired once the participant had given a set number of replies in the Exchange.
The Trigger was set at six replies for the Open Answer Exchange (the cue plus at least five adaptive follow-up Questions) and at four for each aspect-specific Exchange (the cue plus at least three follow-up Questions).
Participants could continue answering beyond this point if they indicated they had more to share.
For the Likert Exchanges, the Trigger was set at one reply, so that exactly one numerical response was collected before advancing.
Each of the four aspects is therefore measured by an Exchange, a Likert item, and a thematic code (see Section~\ref{sec:data-analysis}).
Table~\ref{tab:aspect-names} gives the name used for each throughout the paper.

\begin{table}[htbp]
\centering
\caption{Names used for the four riPH aspects. Thematic codes are set in italics.}
\label{tab:aspect-names}
\small
\begin{tabular}{>{\raggedright\arraybackslash}p{0.19\textwidth}>{\raggedright\arraybackslash}p{0.20\textwidth}>{\raggedright\arraybackslash}p{0.30\textwidth}>{\raggedright\arraybackslash}p{0.16\textwidth}}
\hline
\textbf{Aspect} & \textbf{Exchange and Likert item} & \textbf{Statement} & \textbf{Code} \\
\hline
Illusory self-touch & Self-Touch & I felt as if I was touching my back by myself & \emph{Self-touch} \\
Passivity experience & Other-Touch & I felt as if someone else was touching my back & \emph{Passivity} \\
Presence hallucination & Presence & I felt as if someone was standing close to me (next to me or behind me) & \emph{Sense of presence} \\
Loss of agency & Loss-of-Agency & I felt as if I was not controlling my movements or actions & \emph{Loss of agency} \\
\hline
\end{tabular}
\end{table}

The Interviewer was powered by OpenAI's GPT-4o model (\texttt{gpt-4o-\allowbreak 2024-05-13}) with default API parameters (temperature~1.0, no explicit max token or penalty settings).
Of the five QuIET prompt layers, we configured the Interviewer, Interaction, and Exchange prompts for this case study; the Experiment and Participant prompts were left empty, so that participants were anonymous to the Interviewer.
The \emph{Interviewer prompt} established the agent as an interviewer working at a cognitive neuroscience laboratory, instructed to ask short and concise questions, reiterate questions if needed without adding keywords, and politely redirect off-topic responses.
The \emph{Interaction prompt} instructed the Interviewer to perform a semi-structured interview aimed at understanding the phenomenology of the participant's experience, to remain neutral, to avoid judging or interpreting responses, to refrain from asking multiple questions at once, to avoid leading questions, and to let participants respond before asking clarifying questions.
This prompt prohibited the Interviewer from introducing the keywords ``phenomenology,'' ``hallucination,'' ``presence,'' ``agency,'' ``delay,'' ``synchronized,'' and ``robot,'' or any of their derivatives---these terms could only be used if the participant mentioned them first.
The \emph{Exchange prompt} specified the topic of the current Exchange and how the Interviewer should probe.
For example, the Presence Exchange prompt instructed the Interviewer to explore whether the participant felt someone was close to them and, if so, to ask a follow-up about the perceived location of the presence.
The verbatim text of all three prompt layers is provided in Supplementary Section~\ref{app:full-prompts}.

\subsection{Participants}

Participants were recruited using Sona Systems, an online participant recruitment tool that lists ongoing studies at the host laboratory, as well as through the host university's mailing lists and wider network.
Participants were screened to ensure that they (i) were right-handed, (ii) were between 18 and 35 years old, (iii) were fluent in English, (iv) had good eyesight (or wore contact lenses), (v) had no history of neurological or psychiatric disorders, (vi) were unaware of the purpose of the study, and (vii) had no previous experience with any of the robotic devices used to induce PHs in this paradigm.
Participants gave informed consent and received monetary compensation (20~CHF per hour).

Our target sample size was 28 participants, based on previous studies using this paradigm~\citep{albert2024numerosity}.
A total of 33 participants were recruited.
Four were excluded on the eligibility criteria (two before testing and two after their session, when the age and history criteria were found not to be met) and one because of incomplete chatbot data caused by a software bug.
Data for the remaining 28 participants (13 female, 15 male; age $M = 27.0$, $SD = 4.1$, range 21--34) were included in our analysis.

\subsection{Procedure}

\begin{figure}[tbp]
\centering
\includegraphics[width=\textwidth]{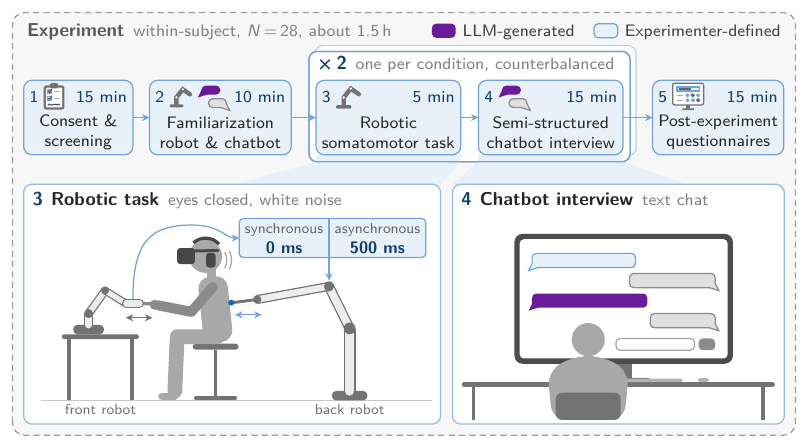}
\caption{Experimental procedure. Each participant completed one session of about 1.5~hours, following the five steps in the top row. Steps 3 and 4 were run twice, once per condition, in counterbalanced order, and the lower panels show them. During the robotic somatomotor task (3), participants sat with their eyes closed, wearing a VR headset and headphones playing white noise, and made poking movements with a front robot. A back robot reproduced these movements on their back with no delay (synchronous) or a 500~ms delay (asynchronous). Each task block lasted 2~min, and the 5~min shown include setup. During the semi-structured chatbot interview (4), participants typed their replies to the conversational agent on a desktop computer. Each Exchange opened with an experimenter-defined cue (blue), and except in the Likert Exchanges, LLM-generated Questions (purple) followed up on the participant's replies (gray).}
\label{fig:procedure}
\end{figure}

Each experimental session lasted approximately 1.5 hours and followed a fixed sequence (Figure~\ref{fig:procedure}).
After consent and screening, participants were familiarized with the robot and completed a familiarization Interaction consisting of three Exchanges: two open-ended questions about their experience with chatbots and technology, followed by a practice Likert scale question.

Participants then performed the robotic somatomotor task in one condition, followed immediately by an interview Interaction with the conversational agent, and then repeated the task and interview in the other condition (order counterbalanced).
During the robotic task, participants sat wearing headphones that played white noise and a VR headset that showed a black screen, and were instructed to close their eyes.
In each two-minute block, participants made poking movements with a front robot while a back robot reproduced these movements on their back, with either no delay (synchronous) or a 500~ms delay (asynchronous).
At the end of each block they opened their eyes and removed the VR headset.
Participants' movements with the front robot were recorded.

After the second interview, participants answered one open-ended question (``How would you describe the chatbot you interacted with during this experiment?'') and completed six questionnaires administered via the REDCap electronic data capture platform~\citep{harris2009research, harris2019redcap}.

\subsection{Instruments}

This subsection describes both the variables measured during the robotic task and chatbot interviews, and the standardized post-experiment questionnaires used to characterize participants' attitudes toward AI, anthropomorphic tendencies, and user experience with the chatbot.

\subsubsection{Measured Variables}

The independent variable was the synchronization of the robotic somatomotor stimulation, manipulated at two levels: synchronous (0~ms delay) and asynchronous (500~ms delay).
The dependent variables were (i) Likert scale ratings (1--7) on four aspects of the experience and (ii) the textual responses provided by participants during the semi-structured interviews.
The order of conditions was counterbalanced across participants.
After exclusions, 15 participants performed the asynchronous condition first and 13 the synchronous condition first.

\subsubsection{Post-Experiment Questionnaires}

After the interviews, participants completed five standardized questionnaires.
These were the User Experience Questionnaire~\citep[UEQ;][]{laugwitz2008construction}, the Attribution of Mental States Questionnaire~\citep[AMS-Q;][]{miraglia2023development}, administered twice (for the agent and for a human), the General Attitudes towards Artificial Intelligence Scale~\citep[GAAIS;][]{schepman2020initial, schepman2023general}, and the Anthropomorphism Questionnaire~\citep[AQ;][]{neave2015influence}.
Participants also completed a sixth homegrown questionnaire on the side effects of the VR headset.
Supplementary Section~\ref{sec:attitudes-results} describes the instruments and reports the results (see Table~\ref{tab:questionnaire-stats}).

\subsection{Data Analysis}
\label{sec:data-analysis}

Our data analysis combined a confirmatory test of the preregistered hypothesis on Likert ratings with exploratory analyses of the agent-elicited text.
The confirmatory analyses used ordinal regression to evaluate the condition effect on each phenomenological aspect, while the exploratory analyses leveraged sentiment analysis, lexical analysis, and LLM-assisted thematic coding to characterize aspects of the experience that Likert items alone could not capture.

\paragraph{Multiple Comparisons Strategy}
For each test family with a well-defined size, we report both the raw $p$-value and a $q$-value from Benjamini--Hochberg (BH) false-discovery-rate (FDR) correction~\citep{benjamini1995controlling}.
The four planned diagonal Likert--code convergent-validity correlations (each Likert aspect paired with its matched code) are evaluated as one family (Section~\ref{sec:convergent-validity}); the four Likert aspect tests (RQ1) as one family; the five per-exchange-topic sentiment contrasts as one family; the four group-level thematic code frequency tests as one family; and the $5 \times 4 = 20$ per-exchange $\times$ per-code frequency tests as one family.
Off-diagonal convergent-validity correlations and other secondary tests are reported descriptively rather than as confirmed findings.

\subsubsection{Confirmatory Analysis}

Likert scale responses were analyzed using cumulative link mixed models (ordinal regression with a logit link function) implemented in R with the \texttt{ordinal} package~\citep{christensen2026ordinal}.
The manipulated variable (synchronous vs.\ asynchronous) was set as a fixed effect with sum contrasts, and random intercepts for each participant were included.
We report the sum-contrast coefficient for the asynchronous condition, $\beta$, i.e., its deviation from the grand mean on the latent logit scale; the full asynchronous-minus-synchronous shift is $2\beta$, and $\exp(2\beta)$ is the odds ratio (OR) of a higher rating in the asynchronous than in the synchronous condition.
Each $\beta$ is given with its standard error and Wald 95\% confidence interval (CI), and each OR with its CI.
All four aspects were analyzed independently.

\subsubsection{Exploratory Analysis}

Before applying the exploratory analyses described below, we ran a uniform preprocessing pipeline on the agent-elicited transcripts.
Each participant response was passed through an automated, LLM-based spellchecking step (OpenAI \texttt{gpt-4o}, temperature~0) instructed to correct typographical errors introduced during the interactive interview while preserving the original phrasing and word choice.
Approximately 45\% of participant messages were altered, almost all by single-word corrections of spelling (e.g., \emph{mouvement}, \emph{pocking}) or capitalization.
The corrected text served as input to all subsequent NLP analyses and is the form in which participant quotes are reproduced in this paper.

Textual responses from the semi-structured interviews were analyzed using two sentiment analysis methods.
Polarity scores were computed using VADER~\citep[Valence Aware Dictionary and sEntiment Reasoner, as implemented in the Natural Language Toolkit;][]{hutto2014vader} and a transformer-based sentiment classifier (SiEBERT;~\citealp{hartmann2023more}), which outputs the probabilities of positive and negative sentiment.
We used the difference of these probabilities, $P(\text{positive}) - P(\text{negative})$, as SiEBERT's polarity, and VADER's compound score as VADER's polarity, both in $[-1, 1]$.
For each exchange topic and condition, and over all exchange topics, we computed participant-level mean sentiment scores and compared them between conditions using paired tests (Wilcoxon signed-rank test or paired $t$-test, depending on whether the Shapiro--Wilk test found both conditions' values normally distributed).
Effect sizes are Cohen's $d_z$ for paired $t$-tests and, for Wilcoxon signed-rank tests, the matched-pairs rank-biserial correlation $r$ computed over the non-zero differences.
Both are given as magnitudes, and the condition means show the direction.
All Wilcoxon signed-rank tests throughout this study used the Pratt method for handling zero differences~\citep{pratt1959remarks}.
In addition to each method's own score, we computed an averaged score (the mean of the VADER and SiEBERT polarities) and a normalized combined score (the average of each method's polarity $z$-scored across all participant messages), which placed both methods on a common scale before combining.
Re-running the sentiment analysis on the raw transcripts gave consistent results.
The overall difference between conditions held for all four measures (VADER $p = .013$, against $.009$ on the corrected text; SiEBERT and both composites $p < .001$), and the per-exchange contrasts that survived FDR correction on the corrected text also survived on the raw text, as did the Loss-of-Agency contrast ($q_{\text{FDR}} = .035$), which was only suggestive on the corrected text.

\begin{figure}[tbp]
\centering
\includegraphics[width=\textwidth]{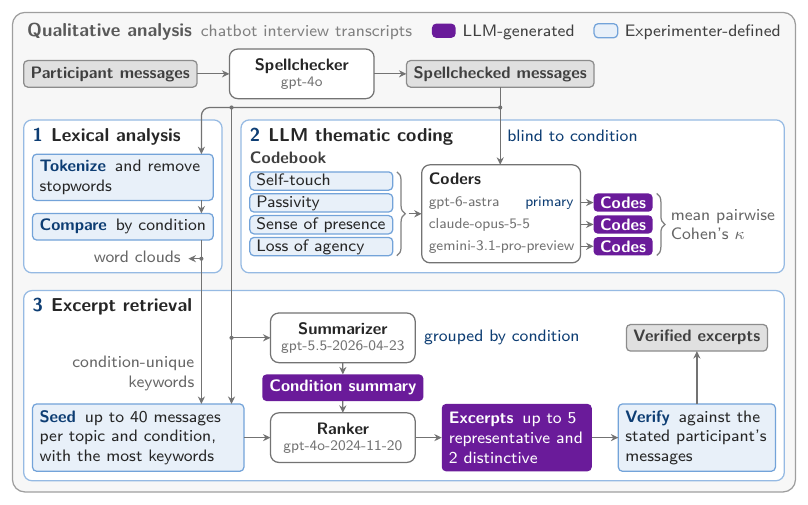}
\caption{Qualitative analysis pipeline. Every participant message went through an LLM spellcheck instructed to correct typographical errors while preserving the original phrasing and word choice. Lexical analysis (Stage~1) compared the vocabularies of the two conditions, giving the word clouds of Figure~\ref{fig:wordclouds} and the condition-unique keywords. In LLM thematic coding (Stage~2), three LLMs from three providers, blind to condition, each coded every message with the codebook of Table~\ref{tab:codebook}. The analyses use the primary coder's codes, and the other two coders' codes are also used in a robustness check (Table~\ref{tab:diagonal-robustness}). Agreement among the three is the mean pairwise Cohen's $\kappa$ (Table~\ref{tab:inter-model-agreement}). In excerpt retrieval (Stage~3; Algorithm~\ref{alg:seed-and-rank}), the keywords seeded up to 40 candidate messages per exchange topic and condition, and an LLM ranker returned representative and distinctive excerpts, guided by a summary contrasting the two conditions. Because the coders were blind to condition, that summary came from a separate, condition-labeled pass (the Summarizer) and served only for ranking. Only excerpts found in a spellchecked message of the stated participant were kept (see Supplementary Section~\ref{app:excerpts}). LLMs are drawn as white boxes, LLM-generated output in purple, experimenter-defined steps and materials in blue, and participant text, including the spellchecked messages, in gray.}
\label{fig:analysis-pipeline}
\end{figure}

Beyond sentiment, we conducted a qualitative analysis of the phenomenological descriptions elicited by the conversational agent.
This analysis followed a three-stage pipeline (Figure~\ref{fig:analysis-pipeline}).
First, we performed a lexical analysis using standard bag-of-words methods.
Participant responses were lowercased, stripped of punctuation, tokenized, and stripped of English stopwords, and the resulting vocabularies were compared between conditions to identify tokens unique to each condition and tokens shared across both.
Second, we used LLMs to perform deductive thematic coding on the participant responses, following directed content analysis~\citep{hsieh2005three} and theory-driven (deductive) thematic analysis~\citep{braun2006using}, augmented with recent methodological recommendations for LLM-assisted qualitative analysis~\citep{dunivin2025scaling, tai2024examination}.
Because our convergent-validity goal is to test whether the agent's free-text elicitation tracks the four prespecified phenomenological aspects of riPH, we designed an aspect-aligned codebook of four \emph{thematic codes}---each a broad phenomenological category for one aspect---rather than a wider exploratory codebook (Table~\ref{tab:codebook}).
The codes are defined independently of the Likert item wording.
Each aspect-specific Exchange, however, opens with the statement of its Likert item, so Section~\ref{sec:convergent-validity} also reports each diagonal without the codes from that Exchange.

\begin{table}[ht]
\centering
\caption{Aspect-aligned thematic codebook (directed/deductive coding). Each code is a broad phenomenological category for one of the four prespecified riPH aspects, defined independently of the Likert item wording.}
\label{tab:codebook}
\small
\begin{tabular}{p{0.22\textwidth}p{0.71\textwidth}}
\hline
\textbf{Code} & \textbf{Definition} \\
\hline
\emph{Self-touch} & Touching or feeling one's own body, or tactile sensation experienced as self-generated / attributed to oneself. \\
\emph{Passivity} & Being touched, contacted, poked, or pushed, where the tactile sensation is experienced as caused by an external source rather than oneself. \\
\emph{Sense of presence} & Felt presence of another being, person, or entity nearby, independent of touch---someone or something is there, behind, or close. \\
\emph{Loss of agency} & Reduced ownership, control, or volition over movement or action---experienced as involuntary, not self-caused, or beyond one's control. \\
\hline
\end{tabular}
\end{table}

The coding was blind to condition.
For each exchange topic, both conditions' participant messages were pooled, shuffled with a fixed seed, and identified only by a neutral index, and the prompt gave no description of the two conditions.
Each LLM was asked to assign codes from the codebook to each message, staying grounded in the participant's words and not over-coding, and returned code assignments only, as JSON constrained by a schema.
To assess inter-model reliability, three LLMs from three providers coded every message independently: OpenAI \texttt{gpt-6-astra}, the primary coder, whose codes are used in the analyses reported below; Anthropic \texttt{claude-opus-5-5}; and Google \texttt{gemini-3.1-pro-preview}.
All three ran with reasoning effort set to \emph{high} and no temperature override, and each coded the data once.
The models, settings, and analyses were fixed in a dated plan in the analysis repository before any of the runs, and every request, the model version each API returned, and the raw responses are versioned there.
Across all four codes and five exchange topics, the mean pairwise Cohen's $\kappa$ between models was $\kappa = .65$ (Landis--Koch ``substantial'' agreement;~\citealp{landis1977measurement}), ranging from $\kappa = .56$ for \emph{Sense of presence} (moderate) to $\kappa = .75$ for \emph{Loss of agency} (substantial); within the Presence Exchange, agreement on \emph{Sense of presence} was moderate ($\kappa = .52$; full breakdown in Table~\ref{tab:inter-model-agreement}).
Agreement was computed over the messages to which at least one model assigned a code, so that messages all three models left uncoded do not inflate the estimate.
Of the 1{,}266 participant messages, the primary coder coded 384, \texttt{claude-opus-5-5} 323, and \texttt{gemini-3.1-pro-preview} 314.

Third, we applied a two-step \emph{seed-and-rank} procedure to surface illustrative phenomenological excerpts from the transcripts (Algorithm~\ref{alg:seed-and-rank} in Supplementary Section~\ref{app:excerpts}).
In the seeding step, the condition-unique keywords identified in the lexical analysis were used as retrieval terms.
For each (exchange topic, condition) pair, the set of candidate participant messages was restricted to those containing at least one condition-unique seed term, and the 40 candidates containing the most seed terms were retained.
In the ranking step, an LLM (OpenAI \texttt{gpt-4o-2024-11-20}, temperature~0) was prompted with the seeded candidate set together with a summary contrasting the two conditions for that exchange topic, and asked to return, for that condition, up to five representative excerpts and up to two distinctive excerpts---those most clearly attributable to one condition rather than the other.
A coder blind to condition cannot produce such a summary, so it came from a separate, condition-labeled LLM pass (OpenAI \texttt{gpt-5.5-2026-04-23}), which was given each topic's messages grouped by condition and produced a structured comparison of phenomenological features across conditions, grounded in participant quotes.
This pass serves only to rank illustrative excerpts, and none of its output is reported as a result.
All returned excerpts were verified against the transcripts by case-insensitive string matching, to guard against hallucinated or modified quotes~\citep{ziems2024can}.
An excerpt was accepted only if it matched, or was contained in, a message of the stated participant in the stated exchange topic and condition.

\paragraph{Interviewer Fidelity}
To check whether the Interviewer followed its prompt, we audited its 1{,}266 LLM-generated follow-up Questions (the experimenter-defined cues excluded), one after each participant reply in the Open Answer and aspect-specific Exchanges.
For each follow-up we recorded its length, whether it contained more than one question, and whether it used a prohibited keyword or a derivative (Section~\ref{sec:case-study-agent}) before the participant had used it in the same Interaction.
Uses of \emph{presence} in the Presence Exchange were counted separately, because that Exchange's prompt called for them.
On the basis of the preceding messages, each remaining use was classified as either \emph{labeling} something the participant had already described in other words or \emph{introducing} a concept the participant had not raised.
This split was made by a separate AI coder that was not blind to condition, and an author checked every case.
We compared these measures, and the sentiment of the follow-ups (VADER and SiEBERT, combined as for participant messages but $z$-scored across the follow-ups), between conditions within participants (Wilcoxon signed-rank, Pratt).
To ask whether the Interviewer's tone followed the participant's or the reverse, we fitted two linear mixed models with random intercepts per participant.
One regressed follow-up sentiment on condition and on the sentiment of the participant's earlier messages in the Interaction, and the other regressed participant sentiment on condition and on the sentiment of the follow-up being answered.

\section{Results}
\label{sec:results}

We first report how the Interviewer behaved (Section~\ref{sec:interviewer-results}), then the confirmatory Likert results (RQ1; Section~\ref{sec:likert-results}) and the exploratory analyses of the text (RQ2; Sections~\ref{sec:sentiment-results} and~\ref{sec:phenomenological-results}).
Within each prespecified family of tests we report BH $q_{\text{FDR}}$ values alongside the uncorrected statistics; $p$-values outside these families are uncorrected.

\subsection{Interviewer Behavior}
\label{sec:interviewer-results}

Follow-up Questions were short ($M = 12.6$ words, $SD = 3.3$) and almost always single questions (7 of 1{,}266 contained more than one question mark), and their number, length, and rate of compound questions did not differ between conditions (all $p > .90$).
In 40 follow-ups (3.2\%; 22 of 56 Interactions) the Interviewer used a prohibited keyword before the participant had: \emph{delay} (16), \emph{presence} (14), and \emph{synchronized} or a derivative (11), with one follow-up using two of them.
Such follow-ups did not differ in frequency between conditions (per Interaction: $M_{\text{sync}} = 0.57$, $SD = 0.88$; $M_{\text{async}} = 0.86$, $SD = 1.21$; Wilcoxon signed-rank test, $W = 110.5$, $p = .26$, $r = .24$).
The Interviewer used \emph{robot} only after the participant had, and it never used \emph{phenomenology}, \emph{agency}, or \emph{hallucination}.
Thirteen of the 14 uses of \emph{presence} were expected, since the Presence Exchange prompt asked the Interviewer to follow an affirmative answer with a question about ``the location of that presence'' (Supplementary Section~\ref{app:full-prompts}), as in ``Can you describe where you felt this presence?''
Where the Exchange prompt differed from the general restriction in the Interaction prompt, the Interviewer followed the Exchange prompt.
This is consistent with how the prompt layers are ordered, with the most specific layer presented last (Section~\ref{sec:quiet-prompting}).
Of the other 27 follow-ups, 13 labeled something the participant had already described in other words, such as ``that delay'' after a participant reported a ``1-2 sec difference.''
The remaining 14 introduced the concept, each by asking about a delay or about synchrony.
These 14 introductions, seven after synchronous and seven after asynchronous blocks, occurred in 12 Interactions of 10 participants, including the first interviews of five participants, that is, before their second robotic block.

\subsection{Likert Scale Ratings (RQ1)}
\label{sec:likert-results}

\begin{figure}[tbp]
\centering
\includegraphics[width=\linewidth]{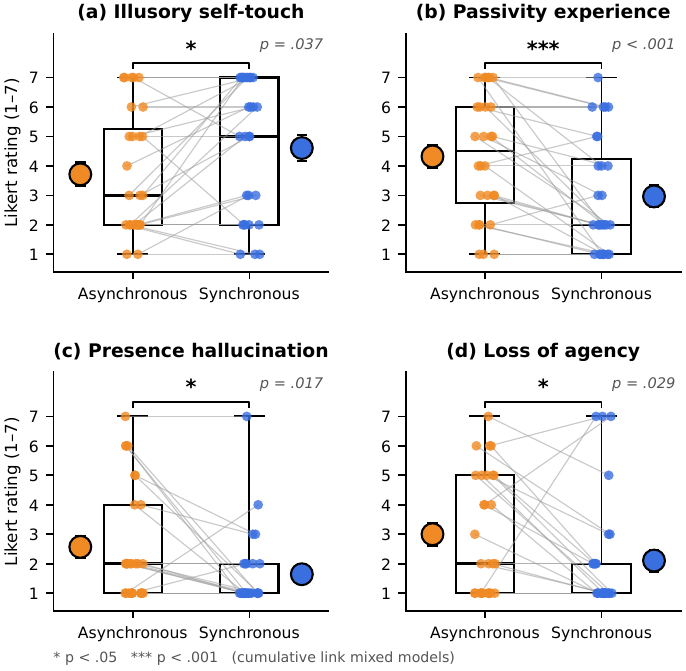}
\caption{The conversational agent reproduced the established riPH pattern.
Asynchronous stimulation increased ratings of (b)~passivity experience, (c)~PH, and (d)~loss of agency and decreased ratings of (a)~illusory self-touch. Likert ratings by condition for each of the four aspects ($N = 28$). Orange: asynchronous (PH-inducing) condition; blue: synchronous condition. Boxes show the median and interquartile range and whiskers the full range; points are individual participants (jittered horizontally), with thin lines connecting each participant's two ratings; the large markers show the group mean $\pm$ standard error. Brackets and $p$-values report the per-aspect condition effect from the cumulative link mixed models (Section~\ref{sec:likert-results}; $^{*}p < .05$, $^{***}p < .001$).}
\label{fig:likert-scale}
\end{figure}

All four aspects showed differences in the expected direction (Figure~\ref{fig:likert-scale}).
For the three preregistered aspects, participants reported significantly higher illusory self-touch ratings in the synchronous compared with the asynchronous condition, consistent with the expected direction ($M_{\text{sync}} = 4.61$, $SD = 2.28$; $M_{\text{async}} = 3.71$, $SD = 2.11$; $\beta = -0.62$, $SE = 0.29$, 95\% CI $[-1.19, -0.04]$, OR $= 0.29$ $[0.09, 0.93]$, $p = .037$, $q_{\text{FDR}} = .037$), significantly higher passivity experience ratings in the asynchronous condition ($M_{\text{sync}} = 2.96$, $SD = 1.95$; $M_{\text{async}} = 4.32$, $SD = 2.09$; $\beta = 1.14$, $SE = 0.32$, 95\% CI $[0.50, 1.77]$, OR $= 9.7$ $[2.7, 34.5]$, $p < .001$, $q_{\text{FDR}} = .002$), and significantly higher PH ratings in the asynchronous condition ($M_{\text{sync}} = 1.64$, $SD = 1.31$; $M_{\text{async}} = 2.57$, $SD = 1.93$; $\beta = 0.76$, $SE = 0.32$, 95\% CI $[0.14, 1.38]$, OR $= 4.6$ $[1.3, 15.9]$, $p = .017$, $q_{\text{FDR}} = .034$).
These results confirm H1 and replicate previous findings.
Ratings collected by the conversational agent thus reproduced the established effects of the paradigm.
Additionally, loss-of-agency ratings---which were measured as part of the paradigm but were not included in the preregistered hypothesis---were significantly higher in the asynchronous condition ($M_{\text{sync}} = 2.11$, $SD = 1.95$; $M_{\text{async}} = 3.00$, $SD = 2.05$; $\beta = 0.70$, $SE = 0.32$, 95\% CI $[0.07, 1.33]$, OR $= 4.0$ $[1.2, 14.2]$, $p = .029$, $q_{\text{FDR}} = .037$), consistent with the pattern observed in prior studies.
All four Likert aspect tests survived BH FDR correction over the four aspects.
Overall, the conversational agent successfully captured the full pattern of questionnaire results observed in earlier studies when questionnaires were given to participants by a human experimenter.
The asynchronous somatomotor conflict significantly increased ratings of passivity experience, PH, and loss of agency, while decreasing self-touch ratings.

\subsection{Sentiment Analysis (RQ2)}
\label{sec:sentiment-results}

To explore further whether the textual responses elicited by the conversational agent carried condition-dependent affective information beyond what the Likert scales captured, we compared sentiment polarity scores between conditions.

\subsubsection{Overall Polarity}

\begin{figure}[tbp]
\centering
\includegraphics[width=0.55\linewidth]{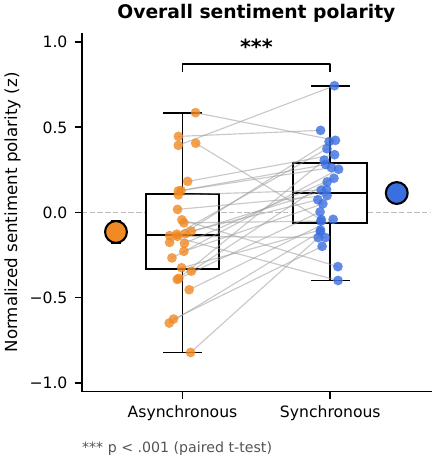}
\caption{Participants used more negative language in the asynchronous (PH-inducing) condition. Overall normalized sentiment polarity (combined $z$-score) by condition, averaged across all exchange topics ($N = 28$). Orange: asynchronous condition; blue: synchronous condition. Boxes show the median and interquartile range and whiskers the full range; points are individual participants (jittered horizontally), with thin lines connecting each participant's two values; the large markers show the group mean $\pm$ standard error ($^{***}p < .001$, paired $t$-test).}
\label{fig:sentiment-results}
\end{figure}

Across all exchange topics and all participant messages, mean sentiment polarity was significantly more negative in the asynchronous condition than in the synchronous condition (Figure~\ref{fig:sentiment-results}).
This pattern was consistent across all four sentiment measures: VADER compound scores ($M_{\text{sync}} = 0.12$, $SD = 0.10$; $M_{\text{async}} = 0.06$, $SD = 0.14$; $t(27) = 2.82$, $p = .009$, $d_z = 0.53$), SiEBERT transformer scores ($M_{\text{sync}} = 0.04$, $SD = 0.29$; $M_{\text{async}} = -0.21$, $SD = 0.30$; $t(27) = 4.04$, $p < .001$, $d_z = 0.76$), the averaged score ($M_{\text{sync}} = 0.08$, $SD = 0.18$; $M_{\text{async}} = -0.08$, $SD = 0.21$; $t(27) = 4.26$, $p < .001$, $d_z = 0.80$), and the normalized combined $z$-score ($M_{\text{sync}} = 0.11$, $SD = 0.26$; $M_{\text{async}} = -0.11$, $SD = 0.34$; $t(27) = 4.09$, $p < .001$, $d_z = 0.77$).
The convergence across both methods and their two composites provides robust evidence that participants expressed more negative sentiment when describing their experience in the asynchronous PH-inducing experimental condition.

\subsubsection{Polarity by Exchange Topic}

Per-exchange analyses using the normalized combined $z$-score revealed that the overall sentiment difference was driven by two of the five exchange topics, with a third suggestive.
The Open Answer Exchange, in which participants described their general experience, showed significantly more negative polarity in the asynchronous condition ($M_{\text{sync}} = 0.25$, $SD = 0.40$; $M_{\text{async}} = -0.05$, $SD = 0.52$; Wilcoxon signed-rank test, $W = 82$, $p = .005$, $q_{\text{FDR}} = .024$, $r = .60$).
Self-Touch responses also showed significantly more negative polarity in the asynchronous condition ($M_{\text{sync}} = 0.18$, $SD = 0.51$; $M_{\text{async}} = -0.17$, $SD = 0.58$; Wilcoxon signed-rank test, $W = 92$, $p = .010$, $q_{\text{FDR}} = .026$, $r = .55$).
Loss-of-Agency responses were also more negative under asynchronous stimulation ($M_{\text{sync}} = 0.08$, $SD = 0.40$; $M_{\text{async}} = -0.14$, $SD = 0.47$; $t(27) = 2.14$, $p = .042$, $d_z = 0.40$), but this contrast did not survive FDR correction over the five per-exchange tests ($q_{\text{FDR}} = .070$) and is reported here as suggestive rather than confirmed.
In contrast, Other-Touch ($M_{\text{sync}} = 0.09$, $SD = 0.36$; $M_{\text{async}} = 0.00$, $SD = 0.38$; $t(27) = 1.21$, $p = .235$, $q_{\text{FDR}} = .235$, $d_z = 0.23$) and Presence ($M_{\text{sync}} = -0.08$, $SD = 0.45$; $M_{\text{async}} = -0.23$, $SD = 0.45$; $t(27) = 1.48$, $p = .151$, $q_{\text{FDR}} = .189$, $d_z = 0.28$) responses did not show significant polarity differences between conditions.

Notably, while the Likert analysis detected significant effects across all four aspects, the sentiment analysis independently identified significant polarity differences for the Self-Touch and Open Answer Exchanges (with Loss-of-Agency suggestive)---but not for the Other-Touch or Presence Exchanges.
The Open Answer Exchange, which was not assessed through a Likert item, provided an additional channel through which the sentiment difference emerged.

\subsubsection{Interviewer Tone}

The Interviewer's own follow-ups were also more negative after asynchronous blocks (combined $z$: $M_{\text{sync}} = 0.13$, $SD = 0.17$; $M_{\text{async}} = -0.14$, $SD = 0.29$; Wilcoxon signed-rank test, $W = 45$, $p < .001$, $r = .78$).
In part this mirrored the participants.
About half of the negative-valence words in the follow-ups (VADER lexicon) had already been used by the participant in the same Interaction.
The tone of the follow-ups also tracked the sentiment of the participant's earlier messages, and with that history in the model the condition effect on the follow-ups shrank from $b = -0.27$ to $b = -0.18$ ($SE = 0.04$, $p < .001$).
Participants' first replies to the fixed cues, which precede any follow-up in an Exchange, did not differ in sentiment between conditions ($t(27) = 0.46$, $p = .65$, $d_z = 0.09$), although the first reply of each interview was marginally less positive after asynchronous blocks ($t(27) = 1.86$, $p = .074$, $d_z = 0.35$).
Their replies to follow-ups did differ ($t(27) = 4.33$, $p < .001$, $d_z = 0.82$), and that difference remained after controlling for the tone of the follow-up being answered ($b = -0.22$, $SE = 0.05$, $p < .001$).
The difference therefore emerges mainly as participants elaborate in answer to follow-up Questions; the Interviewer's tone partly follows theirs, but participants' replies remained more negative after asynchronous blocks when the tone of the follow-up they answered was controlled for.

\subsection{Phenomenological Descriptions (RQ2)}
\label{sec:phenomenological-results}

Across all five exchange topics, the conversational agent elicited an average of 22.8 messages per participant in the synchronous condition ($SD = 2.3$) and 22.4 messages in the asynchronous condition ($SD = 0.8$); the Triggers set a floor of 22 replies in these five Exchanges, so this indicates that participants rarely continued beyond it in either condition.
Interviews lasted about 14 minutes from the first to the last reply ($M_{\text{sync}} = 13.8$, $SD = 7.8$; $M_{\text{async}} = 13.8$, $SD = 6.5$; Wilcoxon signed-rank test, $W = 171$, $p = .48$, $r = .16$), and participants wrote 12.8 words per message in the synchronous condition ($SD = 5.2$) and 13.9 in the asynchronous condition ($SD = 6.4$; $W = 132$, $p = .11$, $r = .35$).

\subsubsection{Lexical Analysis}

\begin{figure}[tbp]
\centering
\includegraphics[width=\linewidth]{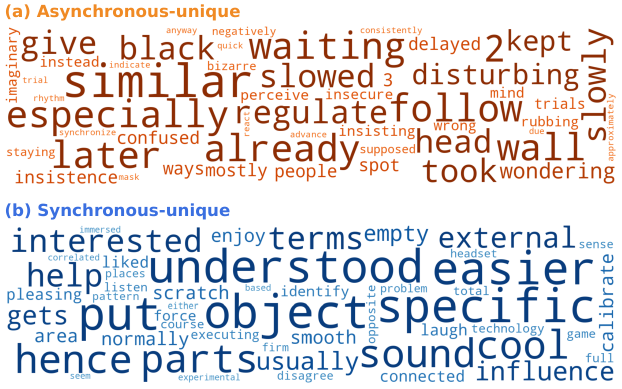}
\caption{Word clouds of condition-unique vocabulary across all exchange topics. Each cloud shows the most frequent words of its set, sized by frequency. (a)~Asynchronous-unique words (orange; 352 in all); (b)~synchronous-unique words (blue; 338 in all).}
\label{fig:wordclouds}
\end{figure}

A bag-of-words analysis identified condition-unique vocabulary across all exchange topics combined.
Of 1{,}150 distinct preprocessed tokens, 460 appeared in both conditions, 338 were unique to the synchronous condition, and 352 were unique to the asynchronous condition.
The synchronous-unique vocabulary was characterized by words reflecting understanding and ease (e.g., \emph{understood}, \emph{easier}, \emph{specific}, \emph{cool}), while the asynchronous-unique vocabulary included terms related to temporal disruption and unfamiliarity (e.g., \emph{waiting}, \emph{slowed}, \emph{later}, \emph{delayed}, \emph{disturbing}; Figure~\ref{fig:wordclouds}).
The words \emph{delay} and \emph{strange} themselves were used in both conditions and are therefore not condition-unique.
Per-exchange analyses revealed that the Loss-of-Agency Exchange showed the largest asymmetry in unique vocabulary (137 synchronous-unique vs.\ 173 asynchronous-unique words, a difference of 36; within-subject permutation test with 10{,}000 permutations, $p_{\text{perm}} = .11$).

\subsubsection{Thematic Coding}

\begin{figure}[tbp]
\centering
\includegraphics[width=\linewidth]{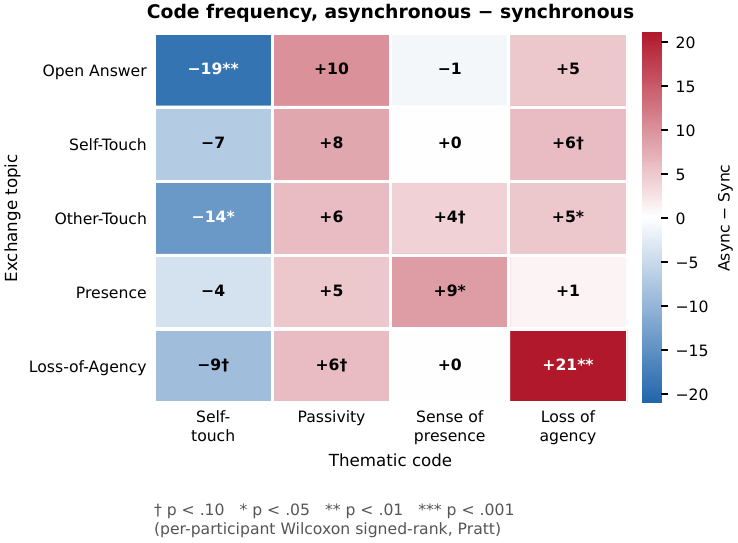}
\caption{Difference in thematic code frequency (asynchronous $-$ synchronous) for each exchange topic. Red cells indicate codes more frequent in the asynchronous condition; blue cells indicate codes more frequent in the synchronous condition. Significance markers are from per-participant Wilcoxon signed-rank tests with the Pratt method for zero differences ($^{\dagger}p<.10$, $^{*}p<.05$, $^{**}p<.01$, $^{***}p<.001$; uncorrected; FDR-corrected $q$-values are given in Section~\ref{sec:phenomenological-results}).}
\label{fig:heatmap}
\end{figure}

Deductive thematic coding with the aspect-aligned four-code codebook (Table~\ref{tab:codebook}; Section~\ref{sec:data-analysis}), by a coder blind to condition, showed differences between conditions in the directions predicted by prior riPH findings for every code; two survived correction and the other two were marginal.
A within-subject permutation test on the overall code distribution (chi-squared statistic with condition labels permuted within participants; 10{,}000 permutations) found a condition difference in the relative frequency of thematic codes ($\chi^2 = 56.11$, $p_{\text{perm}} < .001$).
Per-participant paired tests on code assignment frequencies (Table~\ref{tab:code-frequencies}; Wilcoxon signed-rank with the Pratt method for zero differences) showed \emph{Self-touch} assigned more often in the synchronous condition ($M_{\text{sync}} = 4.04$, $SD = 2.85$; $M_{\text{async}} = 2.14$, $SD = 1.86$; $W = 48$, $p < .001$, $q_{\text{FDR}} = .002$, $r = .79$) and \emph{Loss of agency}, nearly absent in the synchronous condition, assigned more often under asynchronous stimulation, with the largest effect size of the four codes ($M_{\text{sync}} = 0.18$, $SD = 0.48$; $M_{\text{async}} = 1.54$, $SD = 2.30$; $W = 17.5$, $p = .001$, $q_{\text{FDR}} = .002$, $r = .93$).
\emph{Passivity} ($M_{\text{sync}} = 2.46$, $SD = 2.01$; $M_{\text{async}} = 3.71$, $SD = 2.39$; $p = .040$, $q_{\text{FDR}} = .053$) and \emph{Sense of presence} ($M_{\text{sync}} = 0.32$, $SD = 0.82$; $M_{\text{async}} = 0.75$, $SD = 1.24$; $p = .056$, $q_{\text{FDR}} = .056$) were more frequent under asynchronous stimulation, a marginal result after BH FDR correction over the four codes; \emph{Sense of presence} was assigned sparingly (9 times in the synchronous and 21 in the asynchronous condition).
The per-exchange breakdown (Figure~\ref{fig:heatmap}; per-condition counts in Figure~\ref{fig:code-breakdown}) localizes the two surviving effects.
\emph{Loss of agency} was concentrated in the Loss-of-Agency Exchange (2 synchronous vs.\ 23 asynchronous assignments; $p = .001$, $q_{\text{FDR}} = .017$), and \emph{Self-touch} differed most in the Open Answer Exchange (29 synchronous vs.\ 10 asynchronous; $p = .002$, $q_{\text{FDR}} = .017$), the Exchange that opens each interview, before the aspect-specific Exchanges.
\emph{Sense of presence} appeared in the Presence Exchange only under asynchronous stimulation (0 vs.\ 9; $p = .014$, $q_{\text{FDR}} = .096$), and \emph{Loss of agency} ($p = .025$, $q_{\text{FDR}} = .101$) and \emph{Self-touch} ($p = .023$, $q_{\text{FDR}} = .101$) also differed in the Other-Touch Exchange, but none of these survived correction.

\begin{table}[t]
\centering
\caption{Thematic code frequencies by condition under the aspect-aligned four-code codebook (primary coder, blind to condition). Total counts are summed across all five exchange topics. $M$ and $SD$ reflect per-participant code assignment counts ($N = 28$). $W$ and $p$ are from Wilcoxon signed-rank tests (Pratt method for zero differences); $r$ is the matched-pairs rank-biserial correlation over the non-zero differences (magnitude); $q$ is BH FDR-corrected over the four codes.}
\label{tab:code-frequencies}
\small
\resizebox{\textwidth}{!}{%
\begin{tabular}{lcccccccc}
\hline
\textbf{Thematic code} & \textbf{Total} & \textbf{Total} & $M_{\text{sync}}$ & $M_{\text{async}}$ & $W$ & $p$ & $q$ & $r$ \\
 & \textbf{sync} & \textbf{async} & ($SD$) & ($SD$) & & & & \\
\hline
\emph{Self-touch} & 113 & 60 & 4.04 (2.85) & 2.14 (1.86) & 48 & $<$.001 & .002 & .79 \\
\emph{Passivity} & 69 & 104 & 2.46 (2.01) & 3.71 (2.39) & 103 & .040 & .053 & .52 \\
\emph{Sense of presence} & 9 & 21 & 0.32 (0.82) & 0.75 (1.24) & 66.5 & .056 & .056 & .53 \\
\emph{Loss of agency} & 5 & 43 & 0.18 (0.48) & 1.54 (2.30) & 17.5 & .001 & .002 & .93 \\
\hline
\textbf{Total} & \textbf{196} & \textbf{228} & & & & & & \\
\hline
\end{tabular}}
\end{table}

\subsubsection{Condition Contrasts by Exchange Topic}

Below are excerpts selected from the ranked lists returned by the seed-and-rank retrieval (Algorithm~\ref{alg:seed-and-rank}), per exchange topic and with the asynchronous condition first; the full ranked lists are in Supplementary Section~\ref{app:excerpts}.
The combination of lexical analysis, thematic coding, and these verified excerpts revealed coherent phenomenological contrasts between conditions for each exchange topic.

\paragraph{Presence}
In the asynchronous condition, participants described a sense of external presence: ``\emph{I had the impression of someone grab the robot arm and move it like to replicate my approximately movement}'' (S\_25).
In this Exchange, the \emph{Sense of presence} code was assigned only in the asynchronous condition (0 vs.\ 9 instances; $p = .014$, not surviving correction), and participants used language explicitly referencing another entity, sometimes while denying it: ``\emph{There is no presence behind me but the movement was not fluid and it can me thinking I'm not alone}'' (S\_08).
In the synchronous condition, by contrast, participants described comfort and immersion: ``\emph{It helped me to relax and feel like nothing else but me existed at that time}'' (S\_00).

\paragraph{Other-Touch}
In the asynchronous condition, participants linked the delay to a dissociation between action and outcome and to the sense of an external agent: ``\emph{Because of the delay I keep thinking someone is behind me but no}'' (S\_08).
The altered temporal dynamics also changed the qualitative character of touch: ``\emph{it was long and strong, as if the person was rudely poking me}'' (S\_30).
In the synchronous condition, participants instead described the experience as a form of extended self-touch with agency: ``\emph{I was feeling that I was able to reach some parts of my back that could be really difficult if I tried to do it by myself}'' (S\_23).

\paragraph{Self-Touch}
In the asynchronous condition, participants described the delay as disrupting self-attribution: ``\emph{No, the delay made it really strange. I knew I was doing it, but I couldn't feel it and it finally happened later so it was like I wasn't doing it}'' (S\_26).
One participant used a social metaphor: ``\emph{It felt like I was not the only person in the room. It felt annoying in the same way that your sister or brother annoys you when they repeat what you say}'' (S\_27).
In the synchronous condition, participants described the touch as natural and self-generated: ``\emph{The points that I touched with my finger in the space were exactly the same points that I felt touched on my back}'' (S\_10), although one participant described someone behind them even in this condition: ``\emph{it felt as if there was someone behind me/a machine behind me touching me in the back}'' (S\_19).

\paragraph{Loss-of-Agency}
This aspect showed the sharpest phenomenological contrast.
In the asynchronous condition, participants described a progressive loss of control: ``\emph{I felt that I was in control of the initiation of the movement, but I was losing control once it started. The end of the movement was not mine}'' (S\_27).
In the synchronous condition, by contrast, participants reported strong, often emphatic, control: ``\emph{I was in full power of deciding not only at what speed and depth I could guide the finger, but also which areas of my back I would be touching}'' (S\_24).

\paragraph{Open Answer}
When describing their general experience in the asynchronous condition, participants reported temporal disruption and altered agency: ``\emph{There was a bit delay, when I indicated a point in the space I could feel the touch on my back 1 or 2 seconds later}'' (S\_10).
The asynchronous condition also elicited more vivid and affectively charged descriptions, including the presence of someone behind them: ``\emph{I felt like a gun or like a weapon \ldots{} Almost as if there was someone behind me}'' (S\_15).
In the synchronous condition, participants emphasized control, feedback, and relaxation: ``\emph{pleasing \ldots{} a kind of massage on my back}'' (S\_10).

\subsubsection{Convergent Validity: Likert Ratings and Thematic Coding}
\label{sec:convergent-validity}

Because the codebook is aspect-aligned, the convergent-validity test reduces to four prespecified diagonal pairings, one per aspect.
For each diagonal pairing we computed the Spearman correlation across participants between the condition effect on the Likert aspect ($\Delta_{\text{async}-\text{sync}}$ Likert score) and the condition effect on its matched thematic code ($\Delta_{\text{async}-\text{sync}}$ code frequency, summed across all exchange topics), and applied BH FDR correction over the four planned pairings.

\begin{figure}[tbp]
\centering
\includegraphics[width=\textwidth]{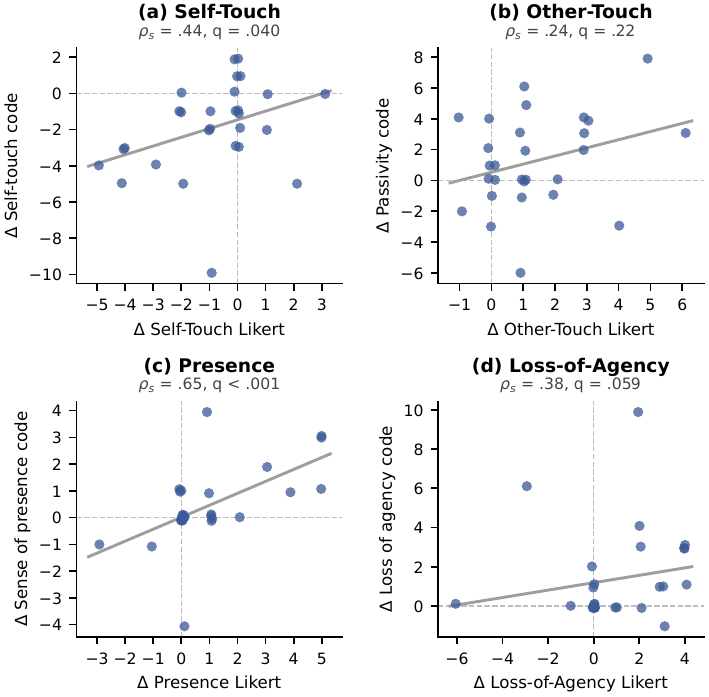}
\caption{The four planned diagonal convergent-validity correlations between within-subject condition effects on Likert ratings and matched thematic code frequencies ($\Delta_{\text{async}-\text{sync}}$, $N = 28$). (a)~Self-Touch Likert $\times$ \emph{Self-touch} code ($\rho_s = .44$, $p = .020$, $q_{\text{FDR}} = .040$). (b)~Other-Touch Likert $\times$ \emph{Passivity} code ($\rho_s = .24$, $p = .22$, $q_{\text{FDR}} = .22$). (c)~Presence Likert $\times$ \emph{Sense of presence} code ($\rho_s = .65$, $p < .001$, $q_{\text{FDR}} < .001$). (d)~Loss-of-Agency Likert $\times$ \emph{Loss of agency} code ($\rho_s = .38$, $p = .044$, $q_{\text{FDR}} = .059$). Codes from the primary coder, blind to condition. BH FDR correction is across the four planned diagonal pairings. Dashed lines mark no condition effect; the solid gray line is the ordinary least-squares fit. Points are jittered slightly to reveal overlapping integer coordinates.}
\label{fig:correlation-scatter}
\end{figure}

Two of the four planned diagonal correlations were significant after FDR correction at $q_{\text{FDR}} < .05$ (Figure~\ref{fig:correlation-scatter}).
The strongest---and the central convergent-validity finding---was between Presence Likert ratings and the \emph{Sense of presence} thematic code.
Participants who showed a larger increase in Presence ratings under asynchronous stimulation also showed a larger increase in \emph{Sense of presence} coding ($\rho_s = .65$, $p < .001$, $q_{\text{FDR}} < .001$; Figure~\ref{fig:correlation-scatter}c).
The correlation held although the group-level difference in \emph{Sense of presence} fell short of significance.
The code was assigned sparingly (30 times, changing between conditions for 13 of the 28 participants), mostly to the participants whose Presence ratings rose most.
The correlation was confirmed by a permutation test that randomly re-paired participants' Likert and code condition effects ($p_{\text{perm}} < .001$, 10{,}000 permutations) and was robust to an alternative rank-based measure (Kendall's $\tau = .57$, $p < .001$).
General responsiveness to the manipulation did not drive the correlation, which remained significant after partialing out the mean condition effect across the other three Likert aspects (partial $\rho_s = .58$, $p = .001$).
Partialing out the condition effect on the number of messages produced (partial $\rho_s = .69$, $p < .001$) or on the total number of thematic code assignments (partial $\rho_s = .60$, $p = .001$) also left it intact, so the relationship is not a by-product of overall verbosity or coding density.
Leave-one-out sensitivity analysis showed the correlation ranging from $\rho_s = .61$ to $.69$ across all 28 participant exclusions.

The Self-Touch Likert difference and the \emph{Self-touch} code difference were also positively correlated ($\rho_s = .44$, $p = .020$, $q_{\text{FDR}} = .040$; Figure~\ref{fig:correlation-scatter}a).
The loss-of-agency diagonal was marginal ($\rho_s = .38$, $p = .044$, $q_{\text{FDR}} = .059$; Figure~\ref{fig:correlation-scatter}d), and the Other-Touch Likert and \emph{Passivity} diagonal was not significant ($\rho_s = .24$, $p = .22$, $q_{\text{FDR}} = .22$; Figure~\ref{fig:correlation-scatter}b).

Two further checks, added after the planned analysis, probe the diagonals (Table~\ref{tab:diagonal-robustness}).
Because each aspect-specific cue repeats the statement of its Likert item, we recomputed each diagonal with the code counted only in the other four Exchanges.
The self-touch diagonal held ($\rho_s = .50$, $q_{\text{FDR}} = .029$), the presence diagonal weakened but stayed positive ($\rho_s = .38$, $p = .044$, $q_{\text{FDR}} = .087$), and the loss-of-agency diagonal rested on its own Exchange ($\rho_s = .15$, $q_{\text{FDR}} = .46$).
Recomputed from the blind codes of the other two coders, the presence diagonal was as strong ($\rho_s = .66$ with \texttt{claude-opus-5-5} and $.71$ with \texttt{gemini-3.1-pro-preview}, both $q_{\text{FDR}} < .001$), whereas the other three diagonals varied between coders, so that one to three of the four survived correction.

The full correlation matrix, including the off-diagonal pairings, is given in Supplementary Section~\ref{app:supplementary-tables} for completeness (Table~\ref{tab:within-subject-corr}; observation-level correlations pooling both conditions in Table~\ref{tab:obs-level-corr}).

\section{Discussion}
\label{sec:discussion}

The present study investigated whether an LLM-powered conversational agent could serve as a valid instrument for capturing phenomenological reports about a specific, experimentally induced altered state of consciousness within a controlled cognitive neuroscience experiment.
Using riPHs as a case study, we deployed the agent in a within-subject experimental design and evaluated its output through confirmatory replication (Likert scale ratings) and through exploratory sentiment analysis and LLM-assisted thematic coding of phenomenological descriptions.
Here we discuss the convergent validity of the text-based measures, what the agent-elicited text adds to the ratings, the broader implications for automated phenomenological interviewing, and the limitations of our approach and directions for future work.

\subsection{Convergent Validity Across Measurement Modalities}

A central finding of this study is that the three measurement modalities---Likert ratings, sentiment analysis, and thematic coding---converge on a coherent picture of the PH experience, with each analysis contributing distinct information.
At the group level, all three modalities detected the expected effects of the riPH manipulation.
Each modality captured a different facet of the experience, with Likert ratings measuring the intensity of each aspect, sentiment analysis capturing the affective valence of participants' descriptions, and thematic coding revealing the content of the experience.

The exploratory convergent-validity analysis (Section~\ref{sec:convergent-validity}) also found agreement between Likert ratings and thematic coding at the individual participant level.
Two of the four planned diagonal Likert--code correlations survived correction, the strongest for presence and the second for self-touch.
These data show that the more strongly a participant's PH rating increased under asynchronous stimulation, the more their references to another presence increased.
The headline presence diagonal was robust to a permutation test, Kendall's $\tau$, leave-one-out exclusions, and partial correlations controlling for general responsiveness, message count, and total code count, and it held with each of the other two coders (Section~\ref{sec:convergent-validity}), so it cannot be attributed to overall verbosity, coding density, or one model's coding.

This pattern of convergence has two implications.
First, it suggests that LLM-assisted thematic coding captures meaningful individual differences in phenomenological experience---and not only condition-level effects, which any sufficiently sensitive instrument might detect.
The fact that participants' free-text descriptions, processed by an automated coder, track their Likert condition effects supports the text-based measurement pipeline as a whole.
The conversational agent successfully elicited phenomenologically relevant descriptions, and a separate LLM effectively identified the relevant themes within them.
Second, the diagonals suggest which aspects of the riPH experience are carried by free-text language at the level of the individual.
\emph{Sense of presence} and \emph{Self-touch} track the ratings, whereas \emph{Loss of agency}, despite the largest group-level effect size of the four codes, tracks them less closely.
Participants described losing control under asynchronous stimulation, but how much more often they did so said less about how much their agency ratings changed, and that diagonal rested on the codes from the Loss-of-Agency Exchange itself (Section~\ref{sec:convergent-validity}).
The full matrix of Likert--code correlations (Table~\ref{tab:within-subject-corr}) adds a further pattern.
The condition effect on the Other-Touch rating tracked \emph{Loss of agency} ($\rho_s = .62$) and \emph{Sense of presence} ($\rho_s = .41$) more closely than \emph{Passivity} ($\rho_s = .24$).
\emph{Passivity} was assigned often in both conditions (on average 2.5 times per participant after synchronous and 3.7 after asynchronous stimulation), which suggests that it picked up descriptions of being touched by the robot, as every participant was, more than the impression that someone else was doing the touching.
In participants' own words, feeling touched by another went together with losing control and sensing another presence, as accounts that treat these as facets of one somatomotor experience would predict~\citep{blanke2014neurological, bernasconi2021robotinduced}.

\subsection{Phenomenological Insights From Agent-Elicited Text}

While the Likert scale results confirm the established pattern of condition effects across all four phenomenological aspects (Section~\ref{sec:likert-results}), the agent-elicited text yielded two findings that the Likert instrument alone could not provide.
First, the thematic codes, assigned without knowledge of the condition, reproduced part of the Likert pattern in participants' own words, with \emph{Self-touch} more frequent after synchronous and \emph{Loss of agency} after asynchronous stimulation, a second line of replication.
Second, the per-exchange breakdown located these effects in a way the Likert items, by construction, cannot.
\emph{Loss of agency} was concentrated in the Exchange that asked about control, but \emph{Self-touch} differed most in the Open Answer Exchange that opens each interview (Figure~\ref{fig:heatmap}).
Before the cue that asks about self-touch, participants described the touch as produced by their own movement far more often after synchronous than after asynchronous stimulation (29 vs.\ 10 assignments).
The open-ended cue makes no reference to touch or to its source, so this difference reflects how participants framed the experience before being asked about it, with two caveats.
The Interviewer's follow-up Questions in that Exchange were generated in response to what participants said, and participants in their second interview had already encountered the aspect-specific cues in their first.

Taken together, the three measurement modalities provided partially overlapping but distinct coverage of the experimental manipulation.
Likert ratings detected significant condition effects across all four aspects, sentiment analysis detected significant effects for two of the five exchange topics (Open Answer and Self-Touch; Loss-of-Agency suggestive), and thematic coding detected significant condition effects on two of the four aspect-aligned codes, with the other two in the expected direction and marginal.
Each lens captures a different facet of the phenomenon---intensity, affective valence, and qualitative content---and together they provide a richer characterization of the PH experience than any single modality could achieve alone, here achieved within a single conversational agent.

\subsection{Implications for Phenomenology in Consciousness Research}

The results of this study support the broader claim that LLM-powered conversational agents can serve as valid tools for phenomenological data collection in cognitive science, neuroscience, and medical experiments (e.g., in patients with Parkinson's disease using the riPH procedure;~\citealp{bernasconi2021robotinduced, albert2024numerosity, potheegadoo2026frontal}).

The QuIET model introduced in Section~\ref{sec:quiet-model} provides a general-purpose framework for deploying conversational agents in experimental settings.
The experimenter retains control over the research design by defining the structure of Interactions (which conditions to probe) and Exchanges (which topics to explore), while the LLM handles the adaptive execution at the Question level---generating contextually appropriate follow-up Questions and managing the conversational flow within each Exchange---and experimenter-defined Triggers decide when the conversation can move on.
This separation of concerns ensures that the experimental protocol is standardized while allowing the conversational execution to be responsive to individual participants' descriptions.
The framework is not specific to PHs.
QuIET could be applied in the same way to other procedures that induce altered states of consciousness, such as body-ownership illusions~\citep{botvinick1998rubber}, self-identification illusions~\citep{lenggenhager2007video}, or changes in visual consciousness~\citep[e.g., continuous flash suppression;][]{salomon2013posing}.
Any experiment that involves semi-structured interviewing about subjective experience can adopt this structure by defining the relevant Exchanges and their associated prompts.

A key advantage of this approach is consistency.
Human interviewers inevitably vary in their probing style, rapport, and attentiveness across participants and sessions---sources of variance that are difficult to measure and impossible to eliminate~\citep{kvale1996interviews}.
The conversational agent receives identical prompting instructions for every participant, removing interviewer fatigue and interpersonal variation; because the model samples its replies, its follow-up Questions still vary, but within limits set by the same configuration.
In this study the Interviewer kept closely to its instructions (Section~\ref{sec:interviewer-results}).
Follow-up Questions were short single questions whose number and length did not differ between conditions.
Where the Presence Exchange prompt called for a word that the Interaction prompt restricted, the more specific Exchange prompt took precedence, consistent with the layered design.
Departures from the instructions were rare.
Only 14 of the 1{,}266 follow-ups (1.1\%) used a prohibited keyword to raise the timing manipulation before the participant had.
They occurred equally often after synchronous and asynchronous blocks, so they are unlikely to account for the differences between conditions.
Such edge cases call for a safeguard, but the Interviewer's overall adherence is an encouraging sign for the layered prompt design of the QuIET model.
The full conversational logs are automatically recorded, providing a complete and reproducible record that enables automated downstream analyses such as the sentiment analysis and thematic coding demonstrated here.
This digital provenance also facilitates replication.
Another research group can deploy the same prompts and QuIET structure and directly compare results.

The scalability of this approach is particularly relevant for domains where phenomenological data are difficult to collect at scale.
Altered states of consciousness---including meditative states, psychedelic experiences, dreams, flow states, and clinical hallucinations---share a core challenge.
These states involve transient experiences that are difficult to articulate and sensitive to how they are probed~\citep{petitmengin2006describing, lutz2002guiding, bernasconi2022}.
Traditional phenomenological interviewing in these domains is resource-intensive, requiring trained interviewers who can sensitively navigate participants' descriptions without introducing bias.
An agent already configured according to the QuIET model could allow people experiencing these phenomena to engage in semi-structured interviews on demand, reporting their experiences closer to the moment they occur and in the field, following a consistent protocol.
On-demand interviewing of this kind has recently been implemented for Descriptive Experience Sampling in daily life~\citep{carmon2026capturing}.
The QuIET model offers a way to scale such data collection.
The conversational agent can conduct interviews in parallel with multiple participants, operate continuously without fatigue, and do so in a manner that is fully documented and reproducible.

Importantly, the automated approach is not intended to replace existing instruments---questionnaires or interviews conducted by people---but to complement them.
Likert scales remain valuable for standardized measurement and cross-study comparison, providing the quantitative anchors that enable statistical inference.
The agent-elicited text, by contrast, enables richer, exploratory analysis than Likert ratings alone---as demonstrated by the aspect-aligned codes reproducing part of the Likert condition pattern in participants' own words and by the self-touch language that surfaced in the Open Answer Exchange.

\subsection{Toward an End-to-End Automated Phenomenology Pipeline}
\label{sec:end-to-end-pipeline}

Beyond the immediate methodological contributions, the present work completes an end-to-end pipeline that prior research had only partially automated.
On the induction side, the riPH paradigm has been progressively automated and extended across modalities and platforms, from the original robotic somatomotor procedure used here~\citep{blanke2014neurological, bernasconi2021robotinduced} to immersive VR~\citep{albert2024numerosity, albert2025extrastriate}.
The VR version automates task and procedure instructions and adds numerosity estimation as a digital-robotic marker of hallucinations and related altered states in healthy and patient populations.
The same somatomotor-conflict logic has since been applied to a different hallucinatory modality---robot-induced auditory-verbal hallucinations~\citep{orepic2024robotically}---and most recently characterized in a pooled analysis of 25 experiments~\citep{dhanis2026pooled}.
In patients with Parkinson's disease, sensitivity to the somatomotor conflict has been linked to frontal subcortical executive dysfunction and minor hallucinations~\citep{potheegadoo2026frontal}.
The agent-based capture and analysis pipeline introduced here automates the other half of the riPH paradigm.
The robotic and VR procedures induce the riPH, and the conversational agent now captures rich phenomenological data about each participant's experience automatically.
While prior work induced PHs robotically but needed a human to administer the assessment, the conversational agent now handles the assessment side without a human interviewer.
This completion has direct implications for portability and scale.
The same agent can be paired with the VR-based induction of \citet{albert2024numerosity}, with auditory-verbal variants of the protocol, or with longitudinal at-home deployments in patient populations such as those with Parkinson's disease---without retooling the assessment infrastructure for each new study.
The VR pairing could also extend the agent's use to remote or home settings.
More broadly, decoupling experimental induction from the assessment apparatus is what makes scaling possible.
Once the assessment layer is software-defined, the bottleneck of phenomenological research shifts from interviewer availability to the experimental manipulation itself.

\subsection{Limitations}

Our study has several limitations that should be noted and addressed in future work.
First, the thematic coding was performed by LLMs, which introduces a dependency on the models' interpretation of the codebook.
Although three LLMs from three providers, all blind to condition, coded every message with substantial agreement overall (mean pairwise $\kappa = .65$;~\citealp{landis1977measurement}) and moderate agreement for \emph{Sense of presence} within the Presence Exchange ($\kappa = .52$; Table~\ref{tab:inter-model-agreement}), and all excerpts returned by the ranking model were verified against the spellchecked transcripts, LLM-based coding remains a black-box process whose systematic biases are not fully characterized.
Second, the conversational agent itself was powered by a single LLM (GPT-4o, fixed across all participants and conditions).
We did not run the agent under alternative LLMs, so the conversational dynamics it produces---probing depth, follow-up phrasing, perceived persona---are tied to that one model.
Systematic validation of the QuIET model with conversational agents powered by different LLMs is needed to ensure that this methodology generalizes across LLM providers, and to benchmark which providers best support the interviewer role.
Third, the sentiment analysis relied on two methods (VADER and SiEBERT) that were not specifically designed for phenomenological text.
While their convergence provides robustness, domain-adapted sentiment models trained on experiential descriptions might yield more nuanced results.
Fourth, the sample and setting limit generalization.
Participants were healthy young adults (21--34 years) recruited at a single site and interviewed in English, which was not necessarily their first language.
Fifth, the Interviewer's adherence to its instructions, although close, was not perfect.
Finally, the Interviewer sampled at the provider's default temperature from a model snapshot that has since been deprecated, so reproducibility here refers to the fully recorded configuration and transcripts rather than to bit-identical conversations.

\subsection{Future Work}

Three questions that we plan to address in future research follow from this work.
First, \emph{prompt sensitivity}.
The design of the agent's prompt itself---persona wording, tone, level of expressed empathy, the specific instructions in the Exchange-level layer---may shape the phenomenological reports it elicits.
The prompting strategy used here (Section~\ref{sec:case-study-agent}; Supplementary Section~\ref{app:full-prompts}) was designed to produce a neutral, concise interviewer, but no systematic study has yet characterized how prompt variation interacts with what participants are willing or able to articulate.
Varying the prompt configuration within the same QuIET scaffolding, on the same task, would address this question.
Second, \emph{human-interviewer comparison}.
The present study did not include a human-interviewer control condition; the validation strategy was instead replication-based (agent-collected Likert ratings against the established human-administered benchmark).
A direct head-to-head comparison between the conversational agent and a trained human interviewer would provide complementary evidence about when automated and human interviewing converge or diverge.
Third, \emph{extension to other altered states and clinical populations}.
The phenomena targeted next are not just an extension of scope but a substantively different challenge.
Clinical hallucinations in Parkinson's disease, meditative states, psychedelic experiences, dreams, and flow states each present longer durations and greater inter-individual variability than riPH, and (for clinical populations) the possibility that participants interact differently with conversational agents.
Whether the agent-based capture and analysis pipeline can detect subtler phenomenological distinctions in these regimes is an open question that the present case study cannot settle.

\section{Conclusion}
\label{sec:conclusion}

In this study, we investigated the use of LLMs to elicit and analyze phenomenological reports.
To guide our approach, we proposed QuIET, a model for scaffolding LLM-powered semi-structured interviews in cognitive neuroscience experiments.
This model makes such interviews a configurable part of an experiment by separating the experimenter-defined protocol from LLM-generated probing.
We then presented a case-study validation in which an agent built on QuIET interviewed participants in the context of an experiment following the riPH paradigm.
Our main results can be summarized as follows.
First, the Likert ratings the agent collected successfully reproduced the condition effects reported by human-administered studies of riPHs.
Second, exploratory analyses of the transcripts partly converged with the ratings and shed light on novel aspects of the phenomenology of riPHs.
Thematic codes assigned by multiple LLMs blind to condition tracked individual Likert condition effects.
With the primary coder, the planned correlations were significant for both the presence and self-touch aspects of our case study.
The strongest, for presence, held with all three coders.
The transcripts also carried natural language insights that complemented the standardized rating items.
For instance, participants used more negative language after asynchronous stimulation and---in the Open Answer Exchange that opens each interview---attributed the touch to their own movement far more often after synchronous than after asynchronous stimulation.
Finally, the agent kept closely to its instructions.
Only 14 of its 1,266 follow-up Questions used a prohibited keyword to raise the timing manipulation before the participant had, and they occurred equally often after synchronous and asynchronous blocks.
Paired with the robotic induction of PHs, the agent completes an end-to-end pipeline from automated induction to automated capture and analysis.
These results position automated phenomenological interviewing as a scalable, consistent, and reproducible complement to existing instruments---one that could be applied in consciousness research wherever the challenge is to capture transient subjective experience with minimal experimenter bias.

\section*{Ethics approval}

All participants gave written informed consent before taking part in the study, in accordance with institutional guidelines and the Declaration of Helsinki.
The research protocol was approved by the local ethics committee (Protocol 2015-00092).

\section*{Declaration of competing interest}

The authors declare the following financial interests/personal relationships which may be considered as potential competing interests: O.B. is an inventor on patent US 10,286,555 B2 (Device, system, and method for robot-controlled induction of the feeling of human presence), held by the Swiss Federal Institute of Technology (EPFL), which covers the robotic induction of presence hallucinations (riPH).
O.B. is an inventor on patent US 10,349,899 B2 (System and method for predicting hallucinations), held by EPFL, which covers a robotic system for the prediction of hallucinations for diagnostic purposes.
O.B., L.A., B.H., F.B., and J.P. are inventors on patent application EP 4659254 A1 (Numerosity estimation impairment measurement system), held by EPFL, which covers the implicit measure of presence hallucinations.
O.B. and F.B. are inventors on US patent application 19/127,963 (System for predicting a prognosis of the neuropsychological and/or neuropsychiatric status in a subject), held by EPFL.
O.B. is a member of the board and shareholder of MindMaze Therapeutics SA.
The other authors declare that they have no known competing financial interests or personal relationships that could have appeared to influence the work reported in this paper.

\section*{CRediT authorship contribution statement}

\textbf{Juan Carlos Farah:} Conceptualization, Data curation, Formal analysis, Investigation, Methodology, Project administration, Resources, Software, Supervision, Validation, Visualization, Writing~-- original draft, Writing~-- review \& editing.

\textbf{Louis Albert:} Conceptualization, Investigation, Methodology, Project administration, Resources, Software, Supervision, Writing~-- review \& editing.

\textbf{Fosco Bernasconi:} Conceptualization, Formal analysis, Funding acquisition, Methodology, Project administration, Resources, Supervision, Validation, Writing~-- review \& editing.

\textbf{Unnat Antani:} Formal analysis, Methodology, Software, Validation, Writing~-- review \& editing.

\textbf{Lucas Burget:} Formal analysis, Investigation, Methodology, Writing~-- review \& editing.

\textbf{Élise Collet:} Investigation, Methodology, Project administration, Writing~-- review \& editing.

\textbf{Grace Hamilton:} Conceptualization, Writing~-- original draft, Writing~-- review \& editing.

\textbf{Angelina Matthey-Junod:} Formal analysis, Validation, Writing~-- review \& editing.

\textbf{Bruno Herbelin:} Conceptualization, Methodology, Project administration, Resources, Supervision, Writing~-- review \& editing.

\textbf{Jevita Potheegadoo:} Conceptualization, Data curation, Investigation, Methodology, Project administration, Resources, Supervision, Validation, Writing~-- review \& editing.

\textbf{Olaf Blanke:} Conceptualization, Funding acquisition, Methodology, Project administration, Resources, Supervision, Validation, Writing~-- original draft, Writing~-- review \& editing.

\section*{Funding and acknowledgments}

This research was supported by the Swiss National Science Foundation (project grant 320030\_188798 to O.B.); Parkinson Suisse and the Synapsis Foundation (to O.B. and F.B.); the Leenaards Foundation (to F.B.); and, to O.B., two donors advised by CARIGEST SA (the Fondazione Teofilo Rossi di Montelera e di Premuda and a donor who wishes to remain anonymous), the Bertarelli Foundation, the Empiris Foundation, and the Wyss Center for Bio and Neuroengineering, Geneva, through the Campus Biotech Lighthouse Partnership for AI-Guided Neuromodulation.
L.A. is supported by a Postdoc.Mobility fellowship from the Swiss National Science Foundation (\mbox{P500-3\_239264}).

Study data were collected and managed using REDCap electronic data capture tools hosted at the Swiss Federal School of Technology (École Polytechnique Fédérale de Lausanne).
REDCap (Research Electronic Data Capture) is a secure, web-based software platform designed to support data capture for research studies, providing 1) an intuitive interface for validated data capture; 2) audit trails for tracking data manipulation and export procedures; 3) automated export procedures for seamless data downloads to common statistical packages; and 4) procedures for data integration and interoperability with external sources.

\section*{Data availability}

The anonymized data supporting the findings of this study are available and will be shared publicly upon publication.

\section*{Declaration of generative AI and AI-assisted technologies in the manuscript preparation process}

During the preparation of this work, the authors used OpenAI's GPT-4o to power the conversational agent that collected data from participants; this agent is the subject of this research and is described in Section~\ref{sec:case-study-agent}.
The authors also used three LLMs---OpenAI \texttt{gpt-6-astra}, Anthropic \texttt{claude-opus-5-5}, and Google \texttt{gemini-3.1-pro-preview}---for the deductive thematic coding of phenomenological descriptions and inter-model agreement analysis, and OpenAI \texttt{gpt-5.5-2026-04-23} for the condition-labeled summaries used to rank excerpts, as described in Section~\ref{sec:data-analysis}.
OpenAI \texttt{gpt-4o} was also used to spellcheck the participant transcripts before analysis, and \texttt{gpt-4o-2024-11-20} to rank candidate excerpts in the seed-and-rank retrieval (Algorithm~\ref{alg:seed-and-rank}).
The authors used Claude (Anthropic), through Claude Code, to help draft and edit the manuscript text, check its internal consistency, write and run some of the analysis scripts, and classify the Interviewer's uses of prohibited keywords, a classification an author then checked (Section~\ref{sec:data-analysis}).
The authors reviewed and edited all content and take full responsibility for the content of the publication.

\bibliographystyle{elsarticle-harv}
\bibliography{refs}

\clearpage
\setcounter{section}{0}
\setcounter{table}{0}
\setcounter{figure}{0}
\setcounter{algorithm}{0}
\renewcommand{\thesection}{S\arabic{section}}
\renewcommand{\thetable}{S\arabic{table}}
\renewcommand{\thefigure}{S\arabic{figure}}
\renewcommand{\thealgorithm}{S\arabic{algorithm}}
\begin{center}
{\Large\bfseries Supplementary Material}
\end{center}

\section{Supplementary Tables and Figures}
\label{app:supplementary-tables}

\begin{table}[ht]
\centering
\caption{Spearman correlations across participants between within-subject condition effects ($\Delta_{\text{async}-\text{sync}}$) on Likert ratings and thematic code frequencies under the aspect-aligned four-code codebook ($N = 28$). Each cell reports $\rho_s$. Diagonal cells ($\diamond$) are the four planned convergent-validity pairings; the off-diagonal cells are reported descriptively. Significance markers are uncorrected; FDR correction across the four planned diagonals is reported in the main text (Section~\ref{sec:convergent-validity}).}
\label{tab:within-subject-corr}
\small
\resizebox{\textwidth}{!}{%
\begin{tabular}{lcccc}
\hline
\textit{Likert item} $\backslash$ \textit{code} & \emph{Self-touch} & \emph{Passivity} & \emph{Sense of presence} & \emph{Loss of agency} \\
\hline
Self-Touch & .44$^{*\diamond}$ & $-$.02 & $-$.03 & $-$.26 \\
Other-Touch & $-$.29 & .24$^{\diamond}$ & .41$^{*}$ & .62$^{***}$ \\
Presence & $-$.09 & .27 & .65$^{***\diamond}$ & .12 \\
Loss-of-Agency & $-$.43$^{*}$ & .22 & .11 & .38$^{*\diamond}$ \\
\hline
\multicolumn{5}{l}{\footnotesize $^{\dagger}p<.10$, $^{*}p<.05$, $^{**}p<.01$, $^{***}p<.001$; $^{\diamond}$ planned diagonal pairing.} \\
\end{tabular}}
\end{table}

\begin{table}[ht]
\centering
\caption{Robustness of the four planned diagonal correlations. Each cell gives the Spearman $\rho_s$ across participants between the condition effects ($\Delta_{\text{async}-\text{sync}}$) on the Likert item and on its matched code ($N = 28$), with the BH $q_{\text{FDR}}$ over the four diagonals of that row in parentheses. \emph{All}: codes counted in all five Exchanges, as in the main analysis. \emph{Other four}: codes counted only in the four Exchanges other than the one whose cue repeats the Likert statement. Columns are the four planned diagonals, named by their code and paired with the Self-Touch, Other-Touch, Presence, and Loss-of-Agency Likert items. The coders are GPT-6 Astra (\texttt{gpt-6-astra}; primary), Claude Opus 5.5 (\texttt{claude-opus-5-5}), and Gemini 3.1 Pro (\texttt{gemini-3.1-pro-preview}); all three coded every message blind to condition, and the primary coder's codes are reported throughout the paper.}
\label{tab:diagonal-robustness}
\footnotesize
\setlength{\tabcolsep}{3pt}
\begin{tabular}{llcccc}
\hline
\textbf{Coder} & \textbf{Exchanges} & \emph{Self-touch} & \emph{Passivity} & \emph{Sense of presence} & \emph{Loss of agency} \\
\hline
GPT-6 Astra & All & .44 (.040) & .24 (.22) & .65 ($<$.001) & .38 (.059) \\
 & Other four & .50 (.029) & .29 (.18) & .38 (.087) & .15 (.46) \\
Claude Opus 5.5 & All & .39 (.066) & .32 (.10) & .66 ($<$.001) & .37 (.066) \\
 & Other four & .43 (.060) & .38 (.060) & .38 (.060) & .16 (.42) \\
Gemini 3.1 Pro & All & .40 (.046) & .22 (.27) & .71 ($<$.001) & .50 (.013) \\
 & Other four & .43 (.042) & .18 (.37) & .48 (.040) & .23 (.32) \\
\hline
\end{tabular}
\end{table}

\begin{table}[ht]
\centering
\caption{Observation-level Spearman correlations between Likert ratings and thematic code frequencies ($N = 56$ participant--condition observations). Each cell reports $\rho_s$. This analysis pools both conditions and does not account for within-subject structure, so the 56 observations are not independent and no significance tests are reported; it is provided as a descriptive complement to the within-subject analysis in Table~\ref{tab:within-subject-corr}.}
\label{tab:obs-level-corr}
\small
\resizebox{\textwidth}{!}{%
\begin{tabular}{lcccc}
\hline
\textit{Likert item} $\backslash$ \textit{code} & \emph{Self-touch} & \emph{Passivity} & \emph{Sense of presence} & \emph{Loss of agency} \\
\hline
Self-Touch & .55$^{\diamond}$ & $-$.25 & $-$.19 & $-$.11 \\
Other-Touch & $-$.29 & .35$^{\diamond}$ & .20 & .15 \\
Presence & $-$.19 & .24 & .44$^{\diamond}$ & .16 \\
Loss-of-Agency & $-$.18 & .14 & $-$.08 & .61$^{\diamond}$ \\
\hline
\multicolumn{5}{l}{\footnotesize $^{\diamond}$ planned diagonal pairing.} \\
\end{tabular}}
\end{table}

\begin{table}[ht]
\centering
\caption{Inter-model coding agreement. Each cell gives Cohen's $\kappa$ for one exchange topic and thematic code, averaged over the three pairs of models (OpenAI \texttt{gpt-6-astra}, Anthropic \texttt{claude-opus-5-5}, Google \texttt{gemini-3.1-pro-preview}), all blind to condition. Each pairwise $\kappa$ treats each code as a binary present/absent decision on each participant message to which at least one model assigned a code; messages that no model coded are excluded, which makes the estimate conservative. The two right-hand columns report the mean across exchange topics per code and its qualitative interpretation~\citep{landis1977measurement}. The bottom row reports the mean across codes per exchange topic. Per-pair mean $\kappa$ across all cells: Anthropic--Google $.65$, Anthropic--OpenAI $.65$, Google--OpenAI $.64$.}
\label{tab:inter-model-agreement}
\small
\resizebox{\textwidth}{!}{%
\begin{tabular}{lccccccl}
\hline
\textbf{Code} & \textbf{Open} & \textbf{Self-} & \textbf{Other-} & \textbf{Presence} & \textbf{Loss-of-} & \textbf{Mean} & \textbf{Level} \\
              & \textbf{Answer} & \textbf{Touch} & \textbf{Touch} &  & \textbf{Agency} & & \\
\hline
\emph{Self-touch}         & $.46$ & $.65$ & $.58$ & $.65$ & $.64$ & $.60$ & moderate \\
\emph{Passivity}          & $.50$ & $.73$ & $.64$ & $.85$ & $.69$ & $.68$ & substantial \\
\emph{Sense of presence}  & $.45$ & $.53$ & $.65$ & $.52$ & $.64$ & $.56$ & moderate \\
\emph{Loss of agency}     & $.86$ & $.70$ & $.87$ & $.66$ & $.66$ & $.75$ & substantial \\
\hline
\textbf{Mean (across codes)} & $.57$ & $.65$ & $.68$ & $.67$ & $.66$ & $\mathbf{.65}$ & substantial \\
\hline
\multicolumn{8}{l}{\footnotesize Interpretation thresholds~\citep{landis1977measurement}: slight $<.21$, fair $.21$--$.40$,} \\
\multicolumn{8}{l}{\footnotesize moderate $.41$--$.60$, substantial $.61$--$.80$, almost perfect $\geq .81$.} \\
\end{tabular}}
\end{table}

\begin{figure}[htbp]
\centering
\includegraphics[width=\linewidth]{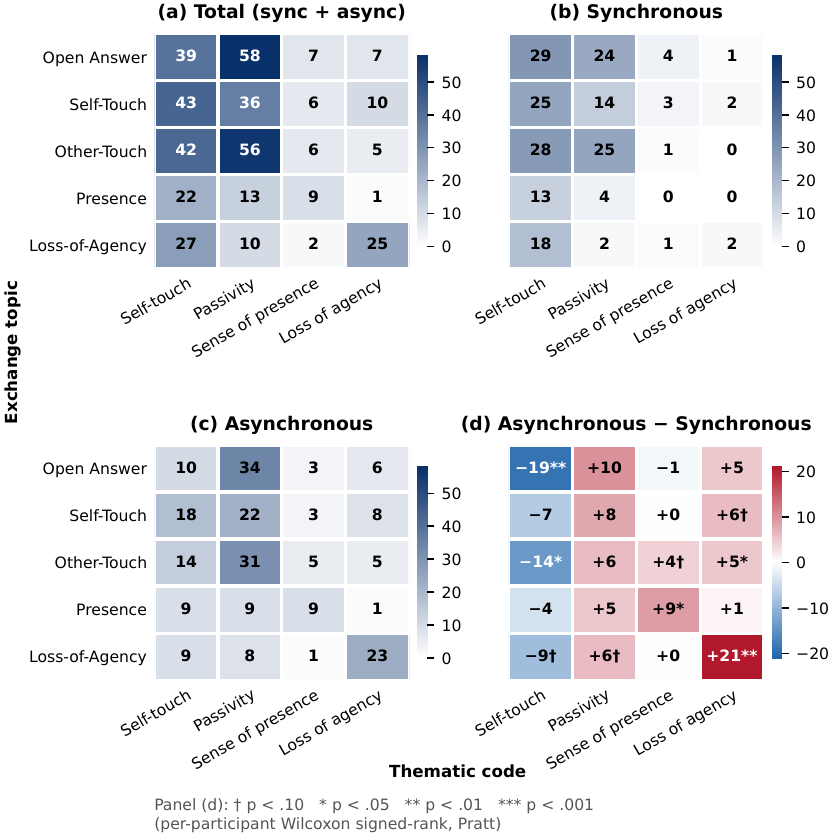}
\caption{Thematic code counts across the five exchange topics, broken down by condition. (a)~Total code counts pooled across both conditions. (b)~Synchronous condition counts. (c)~Asynchronous condition counts. (d)~Asynchronous minus synchronous, with per-participant Wilcoxon signed-rank (Pratt) significance markers ($^{\dagger}p<.10$, $^{*}p<.05$, $^{**}p<.01$, $^{***}p<.001$; uncorrected). Panel (d) reproduces Figure~\ref{fig:heatmap} for direct comparison with the per-condition counts in (b) and (c).}
\label{fig:code-breakdown}
\end{figure}

\begin{table}[ht]
\centering
\caption{Descriptive statistics for the subscales of the five standardized post-experiment questionnaires ($N = 28$).}
\label{tab:questionnaire-stats}
\small
\begin{tabular}{llrrl}
\hline
\textbf{Questionnaire} & \textbf{Subscale} & $M$ & $SD$ & \textbf{Range} \\
\hline
\multirow{6}{*}{UEQ} & Attractiveness & $+$1.10 & 0.99 & [$-$1.17, $+$3.00] \\
 & Perspicuity & $+$1.82 & 0.83 & [0.00, $+$3.00] \\
 & Efficiency & $+$1.71 & 0.68 & [$+$0.50, $+$3.00] \\
 & Dependability & $+$1.32 & 0.67 & [$-$0.25, $+$2.75] \\
 & Stimulation & $+$0.46 & 1.13 & [$-$1.75, $+$3.00] \\
 & Novelty & $-$0.29 & 1.16 & [$-$2.75, $+$2.25] \\
\hline
\multirow{3}{*}{AMS-Q (AI)} & AMS-NP & 2.25 & 0.65 & [1.23, 3.69] \\
 & AMS-N & 1.89 & 0.80 & [1.00, 4.17] \\
 & AMS-S & 1.50 & 0.62 & [1.00, 3.00] \\
\hline
\multirow{3}{*}{AMS-Q (Human)} & AMS-NP & 4.83 & 0.26 & [4.00, 5.00] \\
 & AMS-N & 4.83 & 0.31 & [4.00, 5.00] \\
 & AMS-S & 4.87 & 0.42 & [3.00, 5.00] \\
\hline
\multirow{2}{*}{GAAIS} & Positive & 3.57 & 0.57 & [2.08, 4.67] \\
 & Negative (rev.) & 3.20 & 0.61 & [1.50, 4.12] \\
\hline
\multirow{3}{*}{AQ} & Childhood & 15.11 & 14.64 & [0, 52] \\
 & Adult & 11.82 & 8.95 & [0, 27] \\
 & Total & 26.93 & 21.31 & [0, 75] \\
\hline
\multicolumn{5}{l}{\footnotesize UEQ: $-$3 to $+$3 scale ($> +0.8$ = positive, $< -0.8$ = negative).} \\
\multicolumn{5}{l}{\footnotesize AMS-Q: 1--5 scale. GAAIS: 1--5 scale. AQ: sum scores.} \\
\multicolumn{5}{l}{\footnotesize AMS-NP, neutral/positive mental states; AMS-N, negative mental states;} \\
\multicolumn{5}{l}{\footnotesize AMS-S, sensory states; rev., reverse-scored.} \\
\end{tabular}
\end{table}

\clearpage

\section{Verbatim Prompts Used in the Case Study}
\label{app:full-prompts}

This section reproduces the verbatim text of the three QuIET prompt layers configured for the two main Interactions of the case study (Section~\ref{sec:case-study-agent}); the Experiment and Participant prompts were left empty and are therefore not shown.
The Interviewer prompt and the Interaction prompt were fixed across all participants and Exchanges within each Interaction; the Exchange prompt varied per Exchange.
All text below is verbatim from the deployed configuration.

\subsection{Interviewer Prompt}

\noindent\fbox{\parbox{0.95\textwidth}{\def\baselinestretch{1}\small
You are an interviewer working with the Laboratory of Cognitive Neuroscience (LNCO) at the École Polytechnique Fédérale de Lausanne (EPFL). You ask short and concise questions. If the participant doesn't understand a question, you can reiterate it and provide additional information, without adding keywords or revealing the purpose of the experiment. If the participant goes off-topic, you politely ask them how what they are saying is related to the question you previously asked. Be as neutral as possible, following best practices for semi-structured interviews. Do not judge or congratulate the participant for their responses and do not interpret their answers. Do not ask multiple questions at once and do not suggest responses to your question. Let participants respond before asking clarifying questions.
}}

\subsection{Interaction Prompt (Main Interactions)}

The two main Interactions (synchronous and asynchronous) used an identical Interaction prompt.

\nopagebreak
\noindent\fbox{\parbox{0.95\textwidth}{\def\baselinestretch{1}\small
You will perform a semi-structured interview with a participant who just completed a task as a part of an experiment. You're tasked with better understanding the phenomenology of the experience that the participant just had. Do not introduce the keywords ``phenomenology'', ``agency'', ``presence'', ``hallucination'', ``delay'', ``synchronized'', ``robot'', or any derivatives of these keywords. You can use them only if the participant mentions them first. Be as neutral as possible, following best practices for semi-structured interviews. Do not judge or congratulate the participant for their responses and do not interpret their answers. Do not ask multiple questions at once and do not suggest responses to your question. Let participants respond before asking clarifying questions.
}}

\subsection{Exchange Prompts and Cues}

The nine Exchanges of each main Interaction are listed below in order, each with its cue (shown to the participant) and its Exchange prompt.

\paragraph{E1 --- Open Answer}
\textit{Cue:} ``We have a few minutes to discuss the part of the experiment that you just went through. To start, describe in a few words or phrases what you felt and experienced during the task you just performed.''

\nopagebreak
\noindent\fbox{\parbox{0.95\textwidth}{\def\baselinestretch{1}\small In this part of the semi-structured interview, you seek to get the full picture of the participant's experience during the task by asking the question below. After the participant's initial answer, ask short and concise follow-up questions to get more insight.}}

\paragraph{E2 --- Self-Touch}
\textit{Cue:} ``How would you respond to the following statement: \textbf{I felt as if I was touching my back by myself}?''

\nopagebreak
\noindent\fbox{\parbox{0.95\textwidth}{\def\baselinestretch{1}\small In this part of the semi-structured interview, to get a sense of whether the participant felt as though they were touching their own back, you will ask the question below. After the participant's initial answer, ask short and concise follow-up questions to get more insight.}}

\paragraph{E3 --- Other-Touch}
\textit{Cue:} ``How would you respond to the following statement: \textbf{I felt as if someone else was touching my back}?''

\nopagebreak
\noindent\fbox{\parbox{0.95\textwidth}{\def\baselinestretch{1}\small In this part of the semi-structured interview, to get a sense of whether the participant felt as though someone else was touching their back, you will ask the question below. After the participant's initial answer, ask short and concise follow-up questions to get more insight.}}

\paragraph{E4 --- Presence}
\textit{Cue:} ``How would you respond to the following statement: \textbf{I~felt as if someone was standing close to me (next to me or behind me)}?''

\nopagebreak
\noindent\fbox{\parbox{0.95\textwidth}{\def\baselinestretch{1}\small In this part of the semi-structured interview, to get a sense of whether the participant felt that someone was close to them, you will ask the question below. If the participant indicates that they felt someone was close to them, ask a follow-up question regarding the location of that presence (e.g., ``on the left'', ``on the right'', ``behind them'', ``no precise location''). After the participant's initial answer, ask short and concise follow-up questions to get more insight.}}

\paragraph{E5 --- Loss-of-Agency}
\textit{Cue:} ``How would you respond to the following statement: \textbf{I felt as if I was not controlling my movements or actions}?''

\nopagebreak
\noindent\fbox{\parbox{0.95\textwidth}{\def\baselinestretch{1}\small In this part of the semi-structured interview, to get a sense of whether the participant felt as if they were in control of their movements, you will ask the question below. After the participant's initial answer, ask short and concise follow-up questions to get more insight.}}

\paragraph{E6--E9 --- Likert Scale Exchanges}
The four Likert Exchanges reuse the statement of the corresponding aspect-specific cue, prefixed with ``On a scale of 1--7, please respond to the following statement: \ldots.''
Their Trigger was set to one reply.

\nopagebreak
\noindent\fbox{\parbox{0.95\textwidth}{\def\baselinestretch{1}\small You will ask a Likert scale question to a participant who just completed a task as a part of an experiment. The participant should provide an answer between 1 and 7. If the answer is not a whole number between 1 and 7 (inclusive), ask them to specify a valid answer within the given scale.}}

\section{Top-Ranked Excerpts}
\label{app:excerpts}

This section lists, for each exchange topic and condition, the excerpts surfaced by the seed-and-rank retrieval (Algorithm~\ref{alg:seed-and-rank}; Section~\ref{sec:data-analysis}) in the order in which the ranking model returned them.
For each (topic, condition) pair the model was asked for up to five \emph{representative} excerpts and up to two \emph{distinctive} excerpts (those most clearly attributable to one condition rather than the other); only excerpts that passed the verification against the transcripts are listed, so a few lists are shorter than their budget.
Excerpts are reproduced verbatim from the spellchecked transcripts and are followed by the participant ID.
The excerpts quoted in Section~\ref{sec:phenomenological-results} are drawn from these lists.

\begin{algorithm}[ht]
\caption{Seed-and-rank excerpt retrieval (Stage~3 of the qualitative pipeline).
Lexical seeds restrict the candidates, an LLM ranks within them, and verification rejects any output that does not match a transcript message. $\sqsubseteq$ denotes case-insensitive equality or containment.}
\label{alg:seed-and-rank}
\begin{algorithmic}[1]
\Require Transcripts $T_{t,c}$ for each (exchange topic $t$, condition $c$) pair, where each message $m$ carries a participant ID $\textsc{pid}(m)$; condition-unique vocabularies $K_{\text{sync}}, K_{\text{async}}$ from Stage~1; condition-contrastive summary $\Sigma_t$ (a separate, condition-labeled pass); LLM ranker $\mathcal{L}$, which returns excerpts $m$, each with a stated participant ID $\textsc{pid}(m)$, a label (representative or distinctive), and a rank; candidate cap $n$ (40); per-(topic, condition) excerpt budget $k$ (five representative, two distinctive).
\Ensure Ranked, verified excerpts $E^{*}$, within the excerpt budget $k$ per (topic, condition).
\State $E^{*} \gets \emptyset$
\ForAll{exchange topic $t$}
    \ForAll{condition $c \in \{\text{sync}, \text{async}\}$}
        \State $S_{t,c} \gets \{\,m \in T_{t,c} \mid K_c \cap \textsc{tokens}(m) \neq \emptyset\,\}$ \Comment{seed matches}
        \State $S_{t,c} \gets \textsc{TopBySeedCount}(S_{t,c};\, n)$ \Comment{top $n$ by seed count}
        \State $R_{t,c} \gets \textsc{RankExcerpts}(\mathcal{L},\, S_{t,c},\, \Sigma_t,\, t,\, c;\, k)$ \Comment{LLM ranking}
        \ForAll{$m \in R_{t,c}$}
            \State $M' \gets \{\,m' \in T_{t,c} \mid \textsc{pid}(m') = \textsc{pid}(m)\,\}$ \Comment{stated participant}
            \If{$\textsc{text}(m) \sqsubseteq \textsc{text}(m')$ for some $m' \in M'$}
                \State $E^{*} \gets E^{*} \cup \{(t,\, c,\, m,\, \textsc{pid}(m))\}$
            \EndIf
        \EndFor
    \EndFor
\EndFor
\State \Return $E^{*}$
\end{algorithmic}
\end{algorithm}

\subsection{Presence}

\paragraph{Asynchronous condition (representative)}
\begin{enumerate}
  \item ``\emph{I was surprised in the beginning as I felt that the usual light poking sensation was replaced by a firmer poking. I also noticed that the poking would not stop immediately stop when I stopped moving myself.}''~(S\_24)
  \item ``\emph{rougher, lasted longer and was stronger, it didn't hurt but was a little uncomfortable, like it made me move in my seat a bit}''~(S\_28)
  \item ``\emph{lag makes me uncomfortable}''~(S\_18)
  \item ``\emph{There is no presence behind me but the movement was not fluid and it can me thinking I'm not alone}''~(S\_08)
  \item ``\emph{I was wondering what was really happening behind me, I tried to understand how the movements I was doing with my finger were linked to the one I felt on my back.}''~(S\_15)
\end{enumerate}

\paragraph{Asynchronous condition (distinctive)}
\begin{enumerate}
  \item ``\emph{I had the impression of someone grab the robot arm and move it like to replicate my approximately movement}''~(S\_25)
  \item ``\emph{Maybe when the touch was on the edges of my back it felt like the touch was even rubbing a bit up and insisting.}''~(S\_27)
\end{enumerate}

\paragraph{Synchronous condition (representative)}
\begin{enumerate}
  \item ``\emph{It was a comfortable task. Very relaxing. Almost like a mini massage.}''~(S\_04)
  \item ``\emph{I perceived the robot's actions accordingly to my movements, when would move on the right it would move on the right.}''~(S\_15)
  \item ``\emph{it was quite a pleasant experience, like a gentle massage}''~(S\_19)
  \item ``\emph{When I pushed on the right, the robot touched the right on my back and same thing on the left.}''~(S\_08)
  \item ``\emph{I was relaxed, I felt confident with the robotic arm}''~(S\_10)
\end{enumerate}

\paragraph{Synchronous condition (distinctive)}
\begin{enumerate}
  \item ``\emph{It helped me to relax and feel like nothing else but me existed at that time.}''~(S\_00)
\end{enumerate}

\subsection{Other-Touch}

\paragraph{Asynchronous condition (representative)}
\begin{enumerate}
  \item ``\emph{The fact that my moves were delayed, it was really strange and I couldn't relate myself to these moves.}''~(S\_26)
  \item ``\emph{Because of the delay I keep thinking someone is behind me but no}''~(S\_08)
  \item ``\emph{This time more strongly so, as I could perceive that the system would not stop advancing immediately after I stopped moving my finger.}''~(S\_24)
  \item ``\emph{I wanted the task to finish, compared to the first experiment where I did not mind staying there more time}''~(S\_30)
  \item ``\emph{The difference in intensity made the touch more brutal and less friendly. Like if the robot was up to no good.}''~(S\_27)
\end{enumerate}

\paragraph{Asynchronous condition (distinctive)}
\begin{enumerate}
  \item ``\emph{Yes this was more predominant as I was conscious and aware about that it's not me and someone else is there but I still can say I was aware about the experiment so I was consciousness about it.}''~(S\_07)
  \item ``\emph{it was long and strong, as if the person was rudely poking me}''~(S\_30)
\end{enumerate}

\paragraph{Synchronous condition (representative)}
\begin{enumerate}
  \item ``\emph{The experience was good, it was a kind of massage. It was quite relaxing.}''~(S\_10)
  \item ``\emph{i connected perfectly with the fact that my movements were going to be reflex on what i was going to feel so i started focusing on the sensation and stopped thinking about the movement}''~(S\_11)
  \item ``\emph{It was enjoyable, I was feeling that I was able to reach some parts of my back that could be really difficult if I tried to do it by myself without any help.}''~(S\_23)
  \item ``\emph{somewhat true and somewhat false i would say. I'm aware of the fact that I'm not the one touching my back but I'm also aware of the fact that the movements of my hands control the movements behind me.}''~(S\_04)
  \item ``\emph{It was unique. I was surprised by the technology, as it could replicate the movement of my right index finger on my back}''~(S\_33)
\end{enumerate}

\paragraph{Synchronous condition (distinctive)}
\begin{enumerate}
  \item ``\emph{It was a weird feeling, because I felt like I was touching my back and someone else was at the same time.}''~(S\_00)
  \item ``\emph{like before, too mechanical and no warmth.}''~(S\_06)
\end{enumerate}

\subsection{Self-Touch}

\paragraph{Asynchronous condition (representative)}
\begin{enumerate}
  \item ``\emph{No, the delay made it really strange. I knew I was doing it, but I couldn't feel it and it finally happened later so it was like I wasn't doing it.}''~(S\_26)
  \item ``\emph{As I learned how fast the system would react to my poking, I slowed down a little bit and recalibrated my speed to match the system's. After that, the sensation was diminished}''~(S\_24)
  \item ``\emph{I knew that the positioning of where I poked coordinated to where I got poked in the back but it did not feel like I was poking myself.}''~(S\_19)
  \item ``\emph{I knew that I was the only person generating the movement but I would not say that I felt I was completely in control. I felt like I was touching my back but amplified and deformed by someone or something else, with different intentions.}''~(S\_27)
  \item ``\emph{Every time I pushed my index forward. It wasn't in sync like the previous time, so it felt bizarre.}''~(S\_04)
\end{enumerate}

\paragraph{Asynchronous condition (distinctive)}
\begin{enumerate}
  \item ``\emph{It felt like I was not the only person in the room. It felt annoying in the same way that your sister or brother annoys you when they repeat what you say.}''~(S\_27)
  \item ``\emph{It gave me the sensation of a person or a child nagging me for something}''~(S\_30)
\end{enumerate}

\paragraph{Synchronous condition (representative)}
\begin{enumerate}
  \item ``\emph{I think I used a lighter touch as well as quicker movements and was trying to see how accurate I could get with it}''~(S\_09)
  \item ``\emph{As I could control the amount of pressure and the movements were very responsive it felt more like I was touching my back by myself than in the previous session}''~(S\_09)
  \item ``\emph{The points that I touched with my finger in the space were exactly the same points that I felt touched on my back.}''~(S\_10)
  \item ``\emph{Based on the movement of my hand, I touched places of my back I could not do naturally.}''~(S\_14)
  \item ``\emph{it felt as if there was someone behind me/a machine behind me touching me in the back in corresponding position to where i poked in the air}''~(S\_19)
\end{enumerate}

\paragraph{Synchronous condition (distinctive)}
\begin{enumerate}
  \item ``\emph{I don't really know how to explain it. With my ears being blocked, my eyes being somewhat closed. I could not see my reality. I was completely immersed in a different world.}''~(S\_04)
  \item ``\emph{It was surprising because it felt as if someone poked me to grab my attention or someone wanted me to stand up straighter}''~(S\_30)
\end{enumerate}

\subsection{Loss-of-Agency}

\paragraph{Asynchronous condition (representative)}
\begin{enumerate}
  \item ``\emph{I felt that I was in control of the initiation of the movement, but I was losing control once it started. The end of the movement was not mine.}''~(S\_27)
  \item ``\emph{when i didn't know it was delayed, it felt like something was wrong in the 2-3 first touch.}''~(S\_06)
  \item ``\emph{Yes, at a certain point I felt that the movements were not exactly the ones that I was performing.}''~(S\_11)
  \item ``\emph{I think I slowed down because I thought it couldn't keep up if I were to move too quickly}''~(S\_09)
\end{enumerate}

\paragraph{Asynchronous condition (distinctive)}
\begin{enumerate}
  \item ``\emph{I can relate to the feeling of not being in control. I have never been in space but from the movies I have seen, everything is really slow even if you want to go fast. It's not possible. That the exact feeling I sensed.}''~(S\_04)
  \item ``\emph{As I don't like people to touch me, feeling someone doing it and not being able to tell him to stop was very strange.}''~(S\_26)
\end{enumerate}

\paragraph{Synchronous condition (representative)}
\begin{enumerate}
  \item ``\emph{I felt like I could perfectly change the sensation that I wanted to feel, so when I was poking hard I could perfectly control it and go more soft.}''~(S\_11)
  \item ``\emph{The touches were directly linked to my inputs without interference.}''~(S\_27)
  \item ``\emph{I felt I was able to control everything, once I have understood the spatial location of my hand in relation with my back, I was feeling that the coordination was good, I was feeling that all the time was about coordinate another small thing, one after the other in order to make it feel soft the action-reaction}''~(S\_23)
  \item ``\emph{When I realized that the way I directed the device with my right index finger dictated the movement on my back, I felt like I was in control of the device that was replicating these movements on my back.}''~(S\_33)
  \item ``\emph{I felt that I was in control of my movement and hence causing the poking in my back, it did not however feel like I was myself poking myself in the back.}''~(S\_19)
\end{enumerate}

\paragraph{Synchronous condition (distinctive)}
\begin{enumerate}
  \item ``\emph{At the beginning, I didn't know my finger touched my back. I was surprised. I thought someone was behind me. But no. After that, I pushed on another place on my back and the robot did my movement. It was good.}''~(S\_08)
  \item ``\emph{I was in full power of deciding not only at what speed and depth I could guide the finger, but also which areas of my back I would be touching.}''~(S\_24)
\end{enumerate}

\subsection{Open Answer}

\paragraph{Asynchronous condition (representative)}
\begin{enumerate}
  \item ``\emph{There was a bit delay, when I indicated a point in the space I could feel the touch on my back 1 or 2 seconds later, especially if I moved from a certain point to a far other}''~(S\_10)
  \item ``\emph{In the training, the touch was consistent with my own movement. In the task the touch was longer and seemed to insist. Like if the robot was pushing me to do something. There was a sort of insistence that made it uncomfortable.}''~(S\_27)
  \item ``\emph{As the touch felt more forceful and seemed to linger for a longer period of time, I found myself slowing down my movements}''~(S\_09)
  \item ``\emph{I was in a similar setup but experienced a different reactivity of the system, so that the poking I learnt during the other session had to be adapted.}''~(S\_24)
\end{enumerate}

\paragraph{Asynchronous condition (distinctive)}
\begin{enumerate}
  \item ``\emph{I felt like a gun or like a weapon I would say. Almost as if there was someone behind me.}''~(S\_15)
  \item ``\emph{The task was different from the training. The touch of the robot was much more brutal and disturbing. I found it not pleasant and having to do it for the duration of the experiment was not enjoyable.}''~(S\_27)
\end{enumerate}

\paragraph{Synchronous condition (representative)}
\begin{enumerate}
  \item ``\emph{It was pleasing, today I was really stressed for an exam that I did in the morning, so a kind of massage on my back was nice.}''~(S\_10)
  \item ``\emph{I felt I was poking my finger in front of me and I was getting a feedback from the backside which was correlated in the form of causality in the back.}''~(S\_07)
  \item ``\emph{It feels like the robot was executing my action identically.}''~(S\_25)
  \item ``\emph{There are no specific moments, I think I felt like I was in control throughout the task}''~(S\_33)
  \item ``\emph{Sometimes it was like a surprise, as when someone pokes me to get my attention. And other times I was just feeling the finger poking me and reminding me to stand up straight}''~(S\_30)
\end{enumerate}

\paragraph{Synchronous condition (distinctive)}
\begin{enumerate}
  \item ``\emph{Yes, I feel that any time that you're able to feel more in deep in the experience there is something that takes you out again, like the not well fitting with my finger and the equipment, the limitation of the movement when I tried to touch up, so I feel in general that every small detail was generating a trend to take me out of the experience.}''~(S\_23)
\end{enumerate}

\section{Attitudes and Usability}
\label{sec:attitudes-results}

We administered six post-experiment questionnaires to characterize participants' attitudes toward AI, anthropomorphic tendencies, and user experience with the chatbot (descriptive statistics in Table~\ref{tab:questionnaire-stats}).
The five standardized instruments were (i) the User Experience Questionnaire~\citep[UEQ;][]{laugwitz2008construction}, a 26-item instrument measuring six aspects of user experience (attractiveness, perspicuity, efficiency, dependability, stimulation, novelty) on a 7-point semantic differential scale; (ii) the Attribution of Mental States Questionnaire~\citep[AMS-Q;][]{miraglia2023development} with the chatbot icon as stimulus, measuring the degree to which participants attribute mental states to the agent across three subscales (AMS-NP: neutral/positive mental states, 13~items; AMS-N: negative mental states, 6~items; AMS-S: sensory states, 4~items); (iii) the AMS-Q with human silhouettes as stimulus; (iv) the General Attitudes towards Artificial Intelligence Scale~\citep[GAAIS;][]{schepman2020initial, schepman2023general}, a 20-item scale with positive (12~items) and negative (8~items) subscales; and (v) the Anthropomorphism Questionnaire~\citep[AQ;][]{neave2015influence}, a 20-item measure of anthropomorphic tendencies with childhood (10~items) and adult (10~items) subscales.
A sixth, homegrown questionnaire assessed any symptoms or side effects induced by using the VR headset during the robotic task.

\subsection{User Experience}

The UEQ revealed a generally positive evaluation of the conversational agent (Table~\ref{tab:questionnaire-stats}).
Four of the six subscales exceeded the positive evaluation threshold of $+0.8$~\citep{schrepp2023ueq}: perspicuity ($M = +1.82$, $SD = 0.83$), efficiency ($M = +1.71$, $SD = 0.68$), dependability ($M = +1.32$, $SD = 0.67$), and attractiveness ($M = +1.10$, $SD = 0.99$).
Stimulation ($M = +0.46$, $SD = 1.13$) and novelty ($M = -0.29$, $SD = 1.16$) fell in the neutral range.
This profile---high pragmatic quality (perspicuity, efficiency, dependability) paired with neutral hedonic quality (stimulation, novelty)---is consistent with a tool that participants found clear and functional but not particularly engaging or innovative, which is appropriate for a research instrument designed to be neutral and unobtrusive.

\subsection{Attribution of Mental States}

Participants attributed significantly fewer mental states to the chatbot than to a human across all three AMS-Q subscales~\citep{miraglia2023development}: AMS-NP (neutral/positive mental states: AI $M = 2.25$, $SD = 0.65$; Human $M = 4.83$, $SD = 0.26$; Wilcoxon $p < .001$, $r = 1.00$), AMS-N (negative mental states: AI $M = 1.89$, $SD = 0.80$; Human $M = 4.83$, $SD = 0.31$; $p < .001$, $r = 1.00$), and AMS-S (sensory states: AI $M = 1.50$, $SD = 0.62$; Human $M = 4.87$, $SD = 0.42$; $p < .001$, $r = 1.00$).
The effect sizes (matched-pairs rank-biserial correlations) were uniformly maximal ($r = 1.00$), indicating complete separation.
Every participant rated the human higher than the chatbot on every subscale.
Participants thus perceived the agent as non-human, consistent with the agent having been presented to participants as a chatbot rather than as a person.

\subsection{General Attitudes and Anthropomorphic Tendencies}

Participants reported moderately positive attitudes toward AI on the GAAIS~\citep{schepman2020initial}.
The positive subscale ($M = 3.57$, $SD = 0.57$) was above the midpoint of the 1--5 scale, while the negative subscale (reverse-scored; $M = 3.20$, $SD = 0.61$) indicated moderate disagreement with negative statements about AI.
Scores on the AQ~\citep{neave2015influence} showed substantial individual variability ($M = 26.93$, $SD = 21.31$ out of a possible 120), with childhood anthropomorphism ($M = 15.11$, $SD = 14.64$) slightly higher than adult anthropomorphism ($M = 11.82$, $SD = 8.95$).

Exploratory Spearman correlations between these individual-difference measures and Likert condition effects ($\Delta_{\text{async}-\text{sync}}$) revealed no significant associations (all $p > .05$), suggesting that participants' preexisting attitudes toward AI and anthropomorphic tendencies did not systematically influence how they experienced or reported the experimental manipulation.

\subsection{VR-Related Symptoms}

VR-related symptoms were minimal.
The mean symptom score across all five items was $M = 6.71$ ($SD = 0.43$) on a 1--7 scale where 7 indicates no symptoms.
Eyestrain was the most frequently reported mild symptom ($M = 6.21$, $SD = 1.29$), while fatigue ($M = 6.89$), headache ($M = 6.86$), and difficulty focusing ($M = 6.86$) were near ceiling.
These results make it unlikely that VR-induced discomfort confounded the phenomenological reports.

\end{document}